\documentclass[aps,prl,reprint,superscriptaddress,nofootinbib,floatfix,longbibliography]{revtex4-2}
\usepackage[T1]{fontenc}
\usepackage{amsmath,amssymb,amsthm,mathtools,bm}
\usepackage{graphicx,booktabs,array,microtype}
\usepackage{xcolor}
\definecolor{linkblue}{RGB}{25,71,125}
\usepackage[colorlinks=true,allcolors=linkblue]{hyperref}
\newcommand{\ket}[1]{\lvert#1\rangle}
\newcommand{\bra}[1]{\langle#1\rvert}
\newcommand{\ketbra}[2]{\lvert#1\rangle\!\langle#2\rvert}
\newcommand{\op}[1]{\lvert#1\rangle\!\langle#1\rvert}
\newcommand{\Tr}{\operatorname{Tr}}
\newcommand{\rank}{\operatorname{rank}}
\newcommand{\supp}{\operatorname{supp}}
\newcommand{\wt}{\operatorname{wt}}
\newcommand{\cone}{\operatorname{cone}}
\newcommand{\diag}{\operatorname{diag}}
\newcommand{\STAB}{\mathrm{STAB}}
\newcommand{\F}{\mathbb F}

\newtheorem{theorem}{Theorem}
\newtheorem{lemma}[theorem]{Lemma}
\newtheorem{proposition}[theorem]{Proposition}

\hypersetup{pdftitle={Distilling Magic States from Heterogeneous Inputs},pdfauthor={Songqinghao Yang}}
\begin{document}
\title{Distilling Magic States from Heterogeneous Inputs}
\author{Songqinghao Yang}
\affiliation{Cavendish Laboratory, Department of Physics, University of Cambridge, Cambridge CB3 0HE, United Kingdom}
\begin{abstract}
Can distillation match the cleanest of several independent magic
states? Without a bound on the spread of their errors, no fixed
stabilizer protocol can guarantee this in prime dimension. Even a
finite error factor forces the acceptance rate to vanish as identical inputs approach perfection. For qubit $T$ states with bounded infidelity spread, I find the leading cost of unequal errors at fixed minimum acceptance rate. For independent errors, I give sharp output error bounds at every success rate of the qubit Reed--Muller codes.
\end{abstract}
\maketitle
\raggedbottom
\emph{Introduction.---}
In many fault-tolerant architectures, Clifford gates are
comparatively easy to implement on encoded qubits. These gates
alone cannot achieve universal quantum computation. Gate
teleportation supplies non-Clifford phase gates by consuming
specially prepared ancillas called \emph{magic states}
\cite{GottesmanChuang1999,BravyiKitaev2005,CampbellTerhalVuillot2017}.
To reduce preparation errors, \emph{magic-state distillation} combines
several noisy copies using Clifford gates and Pauli parity checks.
The protocol keeps the output only if the checks pass. Some combinations
of input faults pass every check yet change the decoded logical state.

Performance formulas often assume a common input error probability $p$~\cite{BravyiKitaev2005,Reichardt2005,BravyiHaah2012,MeierEastinKnill2013,CampbellAnwarBrowne2012}.
In a five-to-one logical distillation experiment, input fidelities
varied with position on the processor~\cite{SalesRodriguez2025}.
If one input is already cleaner than the others, will the output improve upon it?
Whereas a factory may route states according to which round prepared them~\cite{Jones2013,CampbellHoward2018,GidneyFowler2019,Litinski2019}, here I ask what a fixed circuit can guarantee when it does not know which input is cleanest.

Even with flawless Clifford gates, the ratio of output error to the smallest
input error can grow arbitrarily large. Consider the $15$-to-$1$ protocol for
the qubit magic state $\ket{T} \coloneqq (\ket{0}+e^{i\pi/4}\ket{1})/\sqrt{2}$.
For each independent input, apply either $I$ or $(X+Y)/\sqrt{2}$ with
equal probability. The second Clifford fixes $\ket{T}$ and changes the sign
of $Z\ket{T}$. Averaging removes the coherence between them and preserves
the fidelity, so infidelity reduces to a phase-flip
probability. Suppose fourteen inputs suffer phase flips with
probability $p$ and the fifteenth with probability $p^4$. The code catches
all single and double phase flips. Of the $35$ triples that pass the
checks and flip the logical phase, seven include the $p^4$ input. The other $28$ triples give the leading
contribution to the conditional output error, $p_{\mathrm{out}} = 28p^3 + O(p^4)$. At small $p$, the distilled output improves upon fourteen inputs, yet its error
exceeds the fifteenth input's error $p^4$ by a factor asymptotic to $28/p$.
This factor diverges as $p \to 0$, even though every input lies well below
threshold and the checks and decoder work perfectly.

Zang \emph{et al.} called the requirement to match the best input
\emph{universality} in entanglement purification~\cite{Zang2025,Zang2026Universal}. Here I determine how close a stabilizer
circuit can come for a known magic state, establish how a calibrated bound on
the error spread restores improvement, and derive the sharp absolute output
error certified when only the pass rate is known.

\emph{Unrestricted error spread.---}
Consider $n\ge2$ independent noisy copies of a known pure magic
state $\ket{\psi}$ in prime dimension $d$, where input $\rho_j$ has infidelity
$p_j=1-\bra{\psi}\rho_j\ket{\psi}$ and $p_{\min}\coloneqq\min_j p_j$ denotes
the smallest input error. Each input has full rank and satisfies
$0<p_j<\delta\le1$, with only the ceiling $\delta$ known, and one fixed
distillation protocol is chosen before seeing the batch. The process can use
ideal Clifford gates, stabilizer ancillas, Pauli measurements, classical
randomness, feedforward, and postselection, returning one output qudit ($d=2$
for qubits) upon acceptance. Requiring a nonzero accepted operation ensures a
positive acceptance probability $A$ on every full-rank batch, with accepted
output infidelity $p_{\mathrm{out}}$.

The goal is to find the smallest factor $C$ for which a fixed protocol
guarantees $p_{\mathrm{out}}\le C p_{\min}$ across every allowed batch of input
magic states. Related resource bounds concern conversion costs or
the distillability of identical copies~\cite{CampbellBrowne2010,Veitch2012,Veitch2014,WangWildeSu2020,FangLiu2020}.
With classically simulable operations, universal purification of an
\emph{unknown} target fails for two identical noisy copies, and numerical
evidence extends that obstruction to three and four copies~\cite{He2026}. Here
the target is known and the copies may differ. To flag errors without ever
rejecting the ideal target $\ket{\psi}$, a measurement outcome must have zero
overlap with $\ket{\psi}$; a projection onto a pure stabilizer state satisfies
this condition exactly when that state is orthogonal to $\ket{\psi}$. Call
such an outcome an \emph{error flag}. For any randomized mixture of tests, divide
the highest flag probability over pure inputs orthogonal to the target by the
lowest, and let $\kappa_\psi$ be the smallest such ratio over all mixtures of
tests that detect every error direction ($\kappa_\psi=\infty$ if none does).
For the qutrit Strange state
$(\ket{1}-\ket{2})/\sqrt{2}$, one randomized test detects all directions
equally well, so $\kappa_\psi=1$. See App.~\ref{app:uniform} for
the link to projective robustness~\cite{Regula2022PRL,Regula2022Quantum}.

\begin{theorem}[Best-input guarantee]\label{thm:optimal}
For $n\ge2$ independent full-rank inputs as above and any ceiling
$0<\delta\le1$, the smallest factor a fixed stabilizer protocol can
guarantee in $p_{\mathrm{out}}\le C p_{\min}$ is
\begin{equation}
 C_n^\star(\psi) = 1 + (n - 1)\kappa_\psi .
 \label{eq:main-opt}
\end{equation}
A finite factor exists exactly when the stabilizer states orthogonal
to the target span its orthogonal complement. Whenever the factor
is finite, one randomized protocol attains it.
\end{theorem}

Since $\kappa_\psi\ge1$, the best factor is at least $n$.
Thus no fixed protocol can guarantee even to match the best input
in any prime dimension. A qubit magic state has no flag because the state orthogonal to any qubit
stabilizer state is itself a stabilizer state, making its ratio unbounded, and
the same holds for the qutrit cubic-phase gate state (App.~\ref{app:uniform}). Here even a finite factor forces the probability of accepting
an error to vanish as any input approaches the target. Different
measurement records cannot cancel. The stabilizer Choi description
\cite{Hostens2005,CampbellBrowne2009,Beverland2020} then forces
each accepted branch to transmit at most one input, up to a
target-preserving Clifford. Every other input must trigger a flag
(App.~\ref{app:uniform}~\cite{SupplementalMaterial}).

When $\kappa_\psi$ is finite, keep one input chosen uniformly at random.
Apply the optimal randomized test independently to each of the other
inputs. Accept only if \emph{all} those inputs trigger a flag.
Among accepted runs, the chance of keeping a given input is inversely
proportional to its flag probability. For example, if one of two inputs
is four times as likely to trigger a flag as the other, the less
frequently flagged input survives in four out of five accepted runs.
Appendix~\ref{app:uniform} proves optimality by semidefinite programming
duality. However, a finite guarantee comes at a cost. Each accepted branch must flag at least
$n-1$ inputs. Suppose each input is the same mixture of the target
with probability $1-p$ and the maximally mixed state on its orthogonal
complement with probability $p$. Any protocol with a finite uniform
factor then satisfies
\begin{equation}
 A(p) \le p^{n-1}.
 \label{eq:main-pcost}
\end{equation}
Consequently, requiring any fixed positive minimum acceptance
makes the worst-case ratio infinite in every prime dimension.
The protocol above selects an existing input, so identical
inputs stay unchanged. Its acceptance on these mixtures is
$[p/(d-1)]^{n-1}$, just $10^{-27}$ at $d=11$, $n=10$ and $p=0.01$.

\begin{table}[tbp]
\centering
\setlength{\tabcolsep}{2pt}
\renewcommand{\arraystretch}{1.12}
\begin{tabular*}{\columnwidth}{@{\extracolsep{\fill}}ccccc@{}}
\toprule
&\multicolumn{1}{c}{All protocols}&\multicolumn{3}{c}{Polynomial code}\\
\cmidrule(lr){2-2}\cmidrule(lr){3-5}
$d$ & $C_n^\star$ & $(n,\ell)$ & Accurate & Leading error\\
\midrule
5  & $21.56$   & $(4,1)$ & 3 & $(3/2)p^2$ \\
7  & $\infty$  & $(6,1)$ & 5 & $(5/2)p^2$ \\
11 & $1159.08$ & $(10,3)$ & 7 & $(21/100)p^4$ \\
13 & $\infty$  & $(12,3)$ & 9 & $(55/192)p^4$ \\
\bottomrule
\end{tabular*}
\caption{Cubic-phase targets with $n=d-1$. Column two gives the
optimal factor for unrestricted errors, rounded when finite.
The polynomial codes~\cite{Campbell2014} do not attain either
finite factor. For these codes under independent symmetric phase
noise, the last two columns give the fewest accurate inputs needed
to remove the error floor and the leading output error at equal
input error $p$.}
\label{tab:main-qudits}
\end{table}

Prime-dimensional distillation protocols target non-Clifford cubic-phase states
$\ket{M_d} \coloneqq d^{-1/2}\sum_{x=0}^{d-1}\omega^{x^3}\ket{x}$ with
$\omega \coloneqq e^{2\pi i/d}$ and prime $d > 3$, generalizing the qubit $\pi/8$
phase state to $d$-level systems~\cite{Campbell2014}. At $d = 5$, cubing
permutes the five residues modulo~$5$, so the five roots of unity in $\ket{M_5}$
sum to zero and make the uniform superposition $\ket{+}$ an orthogonal
stabilizer flag. Shifting the cubic phase produces five such flags spanning the
four-dimensional error subspace. At $d=7$, the only nonzero cubes are $1$ and $-1$, each attained
three times. Even allowing every stabilizer basis, no flag exists. This
number-theoretic split persists across all primes $d > 3$. Define the cubic
exponential sum $S(c) \coloneqq \sum_{x=0}^{d-1}\omega^{x^3+cx}$. Completing
the cube in each stabilizer overlap and averaging over target-preserving
Cliffords yields
\begin{equation}
 \kappa_{M_d} =
 \begin{cases}
 \infty, & d \equiv 1 \pmod{3},\\
 \displaystyle\frac{\max_{c\ne 0}|S(c)|^2}{\min_{c\ne 0}|S(c)|^2},
 & d \equiv 2 \pmod{3},
 \end{cases}
 \label{eq:main-cubic}
\end{equation}
with $d$ stabilizer rays, each orthogonal to $\ket{M_d}$, spanning the error
subspace whenever $d \equiv 2 \pmod{3}$ (see App.~\ref{app:uniform}). At $d = 5$,
$\kappa_{M_5} = [(1+\sqrt{5})/2]^4$, so neighboring prime dimensions exhibit
qualitatively different guarantees (Table~\ref{tab:main-qudits}).

\emph{Bounded error spread.---}
Suppose calibration bounds the spread of qubit $T$ errors by a
factor $1 \le r < \infty$,
so that $p_{\max} \coloneqq \max_j p_j \le r p_{\min}$ and $0 < p_j \le \delta < 1$.
Apply the same independent Clifford averaging as in the opening example.
This reduction preserves the optimal guarantee for qubit $T$ states
because the resulting mixtures are themselves allowed inputs. How many phase
flips a circuit can tolerate then governs distillation: let $D_n$ denote the
fewest flips that can pass the checks and corrupt the output, maximized over
protocols that accept perfect inputs with positive probability. Balada Gaggioli and Mare\v{c}ek
\cite{Balada2026} reduced this problem to a single code projection
and found that quadratic suppression first occurs at nine inputs.
Thus $D_n=1$ for $2\le n\le8$ and $D_9=2$ (App.~\ref{sec:spread}).
The standard Reed--Muller protocol gives $D_{15}\ge3$.

\begin{samepage}
\begin{theorem}[Bounded spread]\label{thm:spread}
At fixed $n$, the optimal worst-case ratio $C_n(r,\delta)$ for $T$ states under
$p_{\max} \le r p_{\min}$ and $p_{\max} \le \delta$ satisfies
\begin{equation}
 C_n(r,\delta) = \Theta_n\!\left(r\delta^{D_n-1}\right)
 \quad (\delta \to 0),
 \label{eq:main-spread}
\end{equation}
uniformly for $1\le r<\infty$. If $D_n \ge 2$, then at all sufficiently small
$\delta$ one extreme batch determines $C_n(r,\delta)$ exactly. Minimize $p_{\mathrm{out}}$ over protocols that first average
over the two Cliffords independently and then permute the inputs
uniformly at random. Evaluate each on the single batch
\begin{equation}
 (p_1, p_2, \ldots, p_n) = (\delta/r, \delta, \delta, \ldots, \delta).
 \label{eq:corner}
\end{equation}
Dividing that minimum output error by $\delta/r$ gives $C_n(r,\delta)$.
\end{theorem}
\end{samepage}

Randomizing the order prevents the circuit from simply keeping
input 1 in Eq.~\eqref{eq:corner}. It preserves any guarantee valid
for every order. At fixed minimum error, both $A$ and
$A p_{\mathrm{out}}$ are affine in each remaining rate. Testing
the extreme rates therefore suffices. Comparing the first accepted
and first harmful fault patterns singles out Eq.~\eqref{eq:corner}
at small $\delta$. The constants in Eq.~\eqref{eq:main-spread}
depend only on $n$.

\emph{A minimum success probability.---}
Requiring the circuit to pass with probability at least $\eta$ on every batch
separates the penalty of unequal quality from the cost of high acceptance. Fix $\eta>0$
strictly below the largest acceptance on perfect inputs among
protocols of order $D_n$. Relative to the optimum with the same
floor at equal rates, the optimal worst-case ratio increases,
to leading order, by the factor
\begin{equation}
 1+\frac{n-D_n}{n}(r-1).
 \label{eq:accept-penalty}
\end{equation}
A pattern of $D_n$ flips misses the cleanest site with probability
$(n-D_n)/n$ after permutation. Only these patterns pay the full
factor $r$. At nine inputs, for example, a tenfold spread costs a
factor of eight as $\delta\to0$. Appendix~\ref{sec:spread} proves this result,
gives the leading coefficient and formulates a finite test for
arbitrary acceptance requirements.

For the $15$-to-$1$ protocol the worst batch is exactly
Eq.~\eqref{eq:corner} throughout $0<\delta\le1/7$. The leading
ratio $(28r+7)\delta^2$ suggests a critical spread near $357$ at
$\delta=0.01$. The exact crossing is $346.157$ to three decimals.
Thus every spread up to $346$ guarantees improvement, while
$347$ admits a counterexample. Acceptance stays above $86\%$. At $0<\delta\le0.01$, $15$-to-$1$
minimizes the worst-case ratio among standard single-round,
one-output triorthogonal protocols on fifteen inputs with
zero-syndrome postselection, including mixtures and permutations
\cite{BravyiHaah2012,NezamiHaah2022}. In this class, suppressing
all single and double faults already fixes the Reed--Muller error
rule. Otherwise just one harmful pattern gives a larger error on
the randomly ordered extreme batch (Appendices~\ref{sec:quality-bounds} and
\ref{app:qrm-family}).
Optimality over arbitrary stabilizer circuits remains open.

\emph{Target tolerances.---}
In practice, a distillation factory may need only to meet a prescribed output
error budget $\varepsilon$. Suppose a subset of ``accurate'' inputs has
error at most $\varepsilon$, while the remaining inputs have errors up to a
fixed ceiling $0 < q < 1$. Throughout the rest of the Letter, zero error rates
are permitted under independent symmetric phase noise, where each nonzero phase
shift at site $j$ carries probability $p_j/(d-1)$ (an extra symmetry assumption
when $d>2$). Each fault on an accurate input costs one power of $\varepsilon$.
To find the leading power in the worst-case output error, count
the fewest accurate inputs on which an undetected logical error
can act (App.~\ref{sec:quality-bounds}).

In the $15$-to-$1$ qubit code, seven accurate inputs on a hyperplane
remove the error floor. Fourteen give quadratic suppression and all
fifteen give cubic suppression. Linear suppression alone need not meet
the budget. Placement also matters for the $15$-qutrit code. Two
suitably chosen inputs can remain noisy while the other thirteen
give quadratic suppression (App.~\ref{app:codes}).

Higher-dimensional polynomial evaluation codes behave even more symmetrically.
In the four-input code at $d = 5$, let $e_j \in \{0,1,2,3,4\}$ record the phase
shift on input $j$. A pattern passes the check when
$e_1 + 2e_2 + 3e_3 + 4e_4 \equiv 0 \pmod{5}$. An accepted pattern corrupts
the decoded state when $e_1 + e_2 + e_3 + e_4 \not\equiv 0 \pmod{5}$.
For instance, $(1,2,0,0)$ passes the check because its weighted sum is $5$,
yet its unweighted sum is $3$, giving a logical error. Every pair of inputs
supports four such harmful patterns among its sixteen nonzero shift pairs.
If one input has error $p^3$ and three have error $p$, each of the three
pairs avoiding the cleanest input contributes $p^2/4$ to leading order.
Thus $p_{\mathrm{out}} = 3p^2/4 + O(p^3)$, again combining overall error
suppression with a diverging ratio to $p_{\min}$. More broadly,
the degree-$\ell$ polynomial codes in Table~\ref{tab:main-qudits}
check that the first $\ell$ weighted sums of the shifts vanish
modulo $d$, using successive powers of the site label as weights.
Any $\ell+1$ sites can support a logical error and no $\ell$ sites can.
Only the number of accurate inputs matters, and
App.~\ref{sec:prime-qudit-distillation} also gives a sharp bound when
calibration constrains a group of inputs collectively.

\emph{Certification from pass rates.---}
What if no prior error bounds are available, and an experiment records only the
fraction of blocks that pass the checks? Under the independent symmetric phase
model with $p_j\le(d-1)/d$, across the punctured first-order Reed--Muller
protocols ($n=2^m-1$, $m\ge4$)~\cite{BravyiKitaev2005,Anderson2014,Landahl2013},
a lower bound $A\ge a$ gives the sharp guarantee
\begin{equation}
 p_{\mathrm{out}}\le
 \begin{cases}
  1/2,&a\le1/4,\\
  t^3/a,&a>1/4,
 \end{cases}
 \quad t=\frac{1-\sqrt{(4a-1)/3}}{2}
 \label{eq:main-pass}
\end{equation}
for $0\le a\le1$ (evaluating $t$ at $a\ge1/4$). When $a\ge1/4$, give each site of one logical
triple error $t$ and leave the rest perfect. A block passes when
none or all three flip, so $A=(1-t)^3+t^3=a$. At $t=1/2$ the
triple already attains the maximum conditional error $1/2$.
Appendix~\ref{sec:acceptance-bounds} rules out every worse
allocation by counting rejected blocks with an even number of flips.

For example, at $A=0.30$ in the $15$-to-$1$ code, the triple
gives $p_{\mathrm{out}}\simeq0.1701$. At the same acceptance,
four linearly independent check columns with error $1-0.30^{1/4}$
and perfect inputs elsewhere give zero output error.
Even at $A=0.99$, fitting one equal rate predicts $p_{\mathrm{out}} \approx 1.054 \times 10^{-8}$,
whereas a noisy triple reaches $3.779 \times 10^{-8}$---larger by a factor of
$3.59$. For the prime-dimensional polynomial codes, equal input error
rates maximize $p_{\mathrm{out}}$ at every attainable acceptance probability $A$.
Appendix~\ref{sec:acceptance-bounds} proves both sharp bounds. For a fixed
number of independent attempts with unchanged input rates, it also shows
how a lower confidence limit on $A$ yields an upper confidence limit on
$p_{\mathrm{out}}$. Pass statistics
alone cannot rule out correlated errors that inject logical triples directly.

\emph{Conclusion.---}
A common error threshold alone cannot guarantee improvement over
the cleanest input. Bounding the spread makes this possible at
small errors, even with a positive minimum success probability. When only the pass rate is available,
the code determines which distribution of errors is most dangerous.
Equal errors maximize the output error for the polynomial codes.
For the qubit family, one noisy triple suffices above the quarter
threshold. In both cases the inference requires a justified noise
model and reliable checks.

\par\emph{Data availability.---}
This article and its Supplemental Material contain all analytical expressions
and numerical results supporting the findings. Every tabulated value follows
directly from the finite sums and polynomial equations in
App.~\ref{app:uniform} and Appendices~\ref{app:qrm-family}--\ref{sec:acceptance-bounds}.

\emph{Conflicts of interest.---}
The author declares no conflicts of interest.

\emph{AI use disclosure.---}
The author conceived the research question and proof strategy and directed the use of ChatGPT (GPT-6.3 Astra, OpenAI) and Gemini (Gemini Carbon, Google) for analytical derivations, numerical calculations, literature synthesis, and manuscript editing. The author checked all derivations and numerical results for the manuscript.

\makeatletter
\immediate\write\@auxout{\string\citation{apsrev42Control}}
\makeatother
\bibliographystyle{apsrev4-2}
\bibliography{references}
\onecolumngrid
\clearpage
\appendix
\setcounter{page}{1}
\renewcommand{\thepage}{S\arabic{page}}
\makeatletter
\@removefromreset{equation}{section}
\makeatother
\setcounter{section}{0}
\setcounter{equation}{0}
\setcounter{theorem}{0}
\setcounter{figure}{0}
\setcounter{table}{0}
\setcounter{secnumdepth}{2}
\renewcommand{\thesection}{S\arabic{section}}
\makeatletter
\renewcommand{\p@subsection}{\thesection.}
\makeatother
\renewcommand{\theequation}{S\arabic{equation}}
\renewcommand{\thetheorem}{S\arabic{theorem}}
\renewcommand{\thefigure}{S\arabic{figure}}
\renewcommand{\thetable}{S\arabic{table}}
\renewcommand{\theHsection}{supp.\arabic{section}}
\renewcommand{\theHequation}{supp.\arabic{equation}}
\renewcommand{\theHtheorem}{supp.\arabic{theorem}}
\renewcommand{\theHfigure}{supp.\arabic{figure}}
\renewcommand{\theHtable}{supp.\arabic{table}}
\begin{center}
{\large\bfseries Supplemental Material}\\[5pt]
{\large Distilling Magic States from Heterogeneous Inputs}\\[5pt]
Songqinghao Yang\\
Cavendish Laboratory, Department of Physics, University of Cambridge, Cambridge CB3 0HE, United Kingdom
\end{center}
\section{Limits without a bound on the spread}
\label{app:uniform}

This appendix proves Theorem~\ref{thm:optimal} and characterizes which
magic-state targets admit a finite best-input factor. Below,
Sec.~\ref{sec:supp-rob} links the flag-sensitivity ratio $\kappa_\psi$ to
projective robustness; Sec.~\ref{opt:thm:main} states the accepted-branch
classification and proves Theorem~\ref{thm:optimal}; Secs.~\ref{app:cubic} and
\ref{sec:supp-other-examples} evaluate $\kappa_\psi$ across cubic-phase and
finite-factor targets; Sec.~\ref{sec:supp-pcost} proves the $p^{n-1}$
acceptance bound on identical inputs; and Sec.~\ref{opt:app:branches}
establishes the accepted-branch decomposition.

Fix $n\ge2$ and a prime $d$. Let $\ket\psi$ be a pure one-qudit
nonstabilizer state in $\mathcal H=\mathbb C^d$. Write
\begin{equation}
 \Pi=\op{\psi},\qquad Q=I-\Pi,\qquad
 p_i=\Tr(Q\rho_i),\qquad p_{\min}=\min_i p_i.
\end{equation}
For a nonzero completely positive, trace-nonincreasing accepted map
$\mathcal M$, let
\begin{equation}
 A(\rho)=\Tr\mathcal M(\rho),\qquad
 N(\rho)=\Tr[Q\mathcal M(\rho)],\qquad
 p_{\mathrm{out}}(\rho)=N(\rho)/A(\rho).
\end{equation}
Here $\rho=\bigotimes_i\rho_i$ with each $\rho_i$ full rank. Thus $A(\rho)>0$, since the nonzero
accepted effect is positive semidefinite. Fix any $0<\delta\le1$. Define
\begin{equation}
 C_n^\star(\psi;\delta)=
 \inf_{\mathcal M\in\mathfrak S_n}
 \ \sup_{\substack{\rho_i>0\\0<p_i<\delta}}
 \frac{p_{\mathrm{out}}(\rho_1\otimes\cdots\otimes\rho_n)}
      {p_{\min}}.
 \label{opt:eq:task}
\end{equation}
Here $\mathfrak S_n$ is the set of nonzero accepted stabilizer maps.
Allowed protocols use stabilizer ancillas, Clifford gates, Pauli
measurements, classical randomization and feedforward, discarding,
and postselection. There is one output qudit. No additional
nonstabilizer state, including a nonstabilizer catalyst, is supplied.
All quantum registers have the same prime local dimension.
Arbitrary directions of error and coherent noise are allowed.

The protocol may depend on $\psi,n,d,\delta$. It must be chosen before
the individual inputs are known. One error can be arbitrarily small
compared with the others. Appendix~\ref{sec:spread} modifies just this part of the promise
for qubit $T$ states. Adaptive subroutines on the same supply
of inputs are included in both settings.

\subsection{Projective robustness on the error subspace}
\label{sec:supp-rob}

Let $\STAB$ denote the convex hull of pure one-qudit stabilizer
states. Regula's projective robustness~\cite{Regula2022PRL,Regula2022Quantum}
takes the cone form
\begin{equation}
 \Omega_{\STAB}(\rho)
 =\inf\{\gamma:\ \rho\preceq W\preceq\gamma\rho,\
                    W\in\cone(\STAB)\}.
 \label{opt:eq:knownmeasure}
\end{equation}
Set
\begin{equation}
 \kappa_\psi=\Omega_{\STAB}\!\left(\frac{Q}{d-1}\right).
 \label{opt:eq:kappa}
\end{equation}
Let $\mathcal S_\perp$ consist of one unit vector for each stabilizer
ray orthogonal to $\psi$. Define
\begin{equation}
 \mathcal C_\psi
 =\cone\{\op{s}:\ s\in\mathcal S_\perp\}.
\end{equation}
The upper operator bound in Eq.~\eqref{opt:eq:knownmeasure} forces every
positive-weight stabilizer projector in $W$ to be orthogonal to
$\psi$. After multiplying by $d-1$,
\begin{equation}
 \kappa_\psi
 =\min\{\kappa\in\mathbb R:\ Q\preceq T\preceq\kappa Q,\
                          T\in\mathcal C_\psi\},
 \label{opt:eq:primal}
\end{equation}
when feasible, and $\kappa_\psi=\infty$ otherwise.
To see why this is the flag ratio in the Letter, normalize any nonzero
$T$ in the cone by its trace. Its expectation in a pure error direction
is the flag probability for a random choice of test. The largest and
smallest probabilities are the extreme eigenvalues on $Q\mathcal H$.
Their ratio is unchanged by rescaling the smallest eigenvalue to one,
which gives Eq.~\eqref{opt:eq:primal}. A strictly positive minimum
exists exactly when the flags span $Q\mathcal H$. The optimal ratio
is one exactly when $Q/(d-1)$ is a stabilizer mixture. 

\subsection{Proof of the optimal factor}
\label{opt:thm:main}

For the upper bound, first suppose the flags span $Q\mathcal H$. Choose $T=\sum_s a_s\op{s}\in\mathcal C_\psi$, with $a_s\ge0$,
whose restricted minimum and maximum eigenvalues are $m>0$ and
$M$. Write $L=\sum_s a_s=\Tr T$. To implement the effect $T/L$
choose $s$ with probability $a_s/L$,
measure a Pauli stabilizer basis containing $s$, and accept the
outcome $s$. Choose an input $i$ uniformly to retain. Apply this test independently to each
other input. Accept only if all tests accept, and output input $i$.
For arbitrary full-rank $\rho_i$, define
\begin{equation}
 \sigma_i=\frac{Q\rho_iQ}{p_i},\qquad
 t_i=\Tr(T\sigma_i)\in[m,M],\qquad
 a_i^{\mathrm{test}}=\frac{p_it_i}{L}.
\end{equation}
Coherences between $\Pi$ and $Q$ do not enter a test supported
on $Q$. The retained input is untouched, so
\begin{equation}
 p_{\mathrm{out}}
 =\frac{\sum_i p_i\prod_{j\ne i}a_j^{\mathrm{test}}}
        {\sum_i\prod_{j\ne i}a_j^{\mathrm{test}}}
 =\frac{\sum_i t_i^{-1}}{\sum_i(p_it_i)^{-1}}.
 \label{opt:eq:selector}
\end{equation}
If $j$ is a best input, then
\begin{equation}
 \frac{p_{\mathrm{out}}}{p_j}
 \le t_j\sum_i t_i^{-1}
 \le 1+(n-1)M/m.
 \label{opt:eq:upper}
\end{equation}
Minimizing $M/m$ gives the upper bound. The optimum is attained because in Eq.~\eqref{opt:eq:primal}, bounded $\kappa$ bounds
$\sum_s a_s=\Tr T$, and the finite set of coefficients has a
convergent feasible subsequence. Section~\ref{opt:app:branches} establishes the
accepted-branch decomposition required for the matching lower bound.

\begin{lemma}[Accepted branches]
\label{opt:lem:branches}
If a fixed stabilizer map has a finite worst-case ratio in the setting of Eq.~\eqref{opt:eq:task},
it has a Kraus representation in which every nonzero branch takes one of the two
forms
\begin{equation}
 K=\alpha\ket{z}\bigotimes_{j=1}^n\bra{s_j},
 \label{opt:eq:prepare}
\end{equation}
\begin{equation}
 K=\alpha U_i\otimes\bigotimes_{j\ne i}\bra{s_j}.
 \label{opt:eq:route}
\end{equation}
Here every $s_j$ is a one-qudit stabilizer state orthogonal
to $\psi$, $z$ is a stabilizer state, and $U_i$ is a Clifford
unitary preserving $\psi$ up to phase. A branch of the second
type retains a unique input $i$, with conditional error exactly
$p_i$. At least one such branch must be present.
\end{lemma}
The universality criterion and the near-perfect-input argument
come from entanglement purification~\cite{Zang2025,Zang2026Universal}.
The latter work also factors successful product Kraus operators in
its setting. Here the restrictions on stabilizer Choi states yield
the two forms above, even when the allowed error factor exceeds one. Suppose a finite factor $C$
works. Send $p_i$ to zero while keeping all other inputs fixed,
full rank, and admissible. The unnormalized error obeys
\begin{equation}
 0\le N(\rho)\le Cp_{\min}A(\rho)\le Cp_i\longrightarrow0.
\end{equation}
Each accepted branch contributes the nonnegative quantity
$\|QK\sqrt{\rho}\|_2^2$, where $\|\cdot\|_2$ is the Hilbert--Schmidt norm.
At the limit, $\sqrt{\rho}$ has full range on the subspace in which
input $i$ is ideal. Each term vanishes separately, so
\begin{equation}
 QK\Pi_i=0
 \quad\text{for every branch and every input }i.
 \label{opt:eq:ideal}
\end{equation}
Here $\Pi_i$ acts as $\Pi$ on input $i$ and as the identity
on the other inputs.
No positive success probability is assumed at the limiting input.
The stabilizer Choi structure then gives
Eqs.~\eqref{opt:eq:prepare}--\eqref{opt:eq:route}. A preparation-only map cannot have finite ratio. Its output is a
stabilizer mixture and has error at least
\begin{equation}
 p_{\STAB}(\psi)
 =\min_{z\in\STAB_{\mathrm{pure}}}
       [1-|\langle z|\psi\rangle|^2]>0,
\end{equation}
whereas all the input errors can approach zero.

On $Q\mathcal H$, the semidefinite dual of Eq.~\eqref{opt:eq:primal} is
\begin{equation}
 \begin{aligned}
 \text{maximize}\quad &\Tr X,\\
 \text{subject to}\quad&
 X,Y\succeq0,\quad\Tr Y=1,\\
 &\Tr[(Y-X)\op{s}]\ge0\quad(s\in\mathcal S_\perp).
 \end{aligned}
 \label{opt:eq:dual}
\end{equation}
The Lagrangian is
\begin{equation}
 \Tr X+\kappa(1-\Tr Y)
       +\sum_s a_s\Tr[(Y-X)\op{s}],
\end{equation}
which fixes both the sign and normalization. If the vectors in $\mathcal S_\perp$
span $Q\mathcal H$, a sufficiently large positive combination
lies above $Q$ on $Q\mathcal H$. Choosing a still larger $\kappa$ gives
strict feasibility, so strong duality applies.

At an optimum write $X=\kappa_\psi a$, $Y=b$, where $a,b$
are density matrices on $Q\mathcal H$. Thus
\begin{equation}
 \Tr(\op{s}b)\ge\kappa_\psi\Tr(\op{s}a)
 \quad(s\in\mathcal S_\perp).
 \label{opt:eq:dualdirections}
\end{equation}
The branch description also gives an exact test for an individual
protocol. Consider any nonzero map with branches of the forms
\eqref{opt:eq:prepare} and \eqref{opt:eq:route}, allowing either
type to be absent. For states $\sigma_i$ on $Q\mathcal H$, let
$r_i$ be the total acceptance of branches retaining input $i$ on
$\bigotimes_j\sigma_j$. Each such branch contributes
$|\alpha|^2\prod_{j\ne i}\langle s_j|\sigma_j|s_j\rangle$.
In particular, $r_i$ is independent of $\sigma_i$.
Let $B$ and $E$ be the acceptance and unnormalized error of the
preparation branches on the same product. Thus
$E\ge p_{\STAB}(\psi)B$.

For the actual inputs set $\sigma_i=Q\rho_iQ/p_i$ and $P=\prod_i p_i$.
An orthogonal test contributes a factor $p_j$ at each tested site,
and a retained input has error $p_i$. Hence
\begin{equation}
 A=P\left(B+\sum_i r_i/p_i\right),\qquad
 N=P\left(E+\sum_i r_i\right).
\end{equation}
This holds even for coherent inputs. At fixed positive definite
error blocks, the exact worst ratio is
\begin{equation}
 \sup_{0<p_i<\delta}\frac{p_{\rm out}}{p_{\min}}
 =\frac{E+\sum_i r_i}{\min_i r_i}.
 \label{opt:eq:fixed-map}
\end{equation}
A positive numerator divided by zero means $+\infty$.
Indeed, $p_{\min}A/P\ge\min_i r_i$. Choose $j$ minimizing $r_j$
and send $p_j$ to zero with all other errors fixed. The denominator
$p_{\min}A/P$ then tends to $r_j$. All these choices are realized
by full-rank states $(1-p_i)\Pi+p_i\sigma_i$. The numerator is
positive since a nonzero branch has positive weight on
positive definite error blocks and $p_{\STAB}(\psi)>0$.
The expression is independent of $\delta$. A missing retaining
position, including in a preparation-only map,
therefore gives an infinite ratio.

The uniform ratio is finite if and only if every $r_i$ is positive
on every product of pure error states. Indeed, for finite $C$ the
inequalities $E+\sum_i r_i\le C r_j$ for all $j$ extend by continuity
to all error blocks. If some $r_j$ vanishes at a tuple, all $r_i$
and $E$ vanish there. Varying $\sigma_j$ arbitrarily leaves $r_j$
zero, so all these quantities still vanish. Repeating for each
coordinate gives a contradiction at positive definite blocks.
Conversely, strict positivity on pure products gives a uniform
positive minimum by compactness, which extends to mixed products
by multilinearity. In the finite case the worst ratio is the maximum
of the right-hand side of Eq.~\eqref{opt:eq:fixed-map} over pure
products. Indeed, each of the above inequalities extends from pure
to mixed products by multilinearity, and pure products can be
approached by positive definite ones.

For a finite-ratio map, first take all blocks equal to $a$
and choose a position $j$ with smallest $r_j$. Replace only its
block by $b$. This leaves $r_j$ unchanged. By the dual
inequality, each other $r_i$ is at least $\kappa_\psi$ times its
original value, term by term. Thus each such $r_i$ is now at
least $\kappa_\psi r_j$. Every $r_i$ is positive even at singular
blocks. The right-hand side of Eq.~\eqref{opt:eq:fixed-map} is therefore
continuous at this tuple and lower-bounds the full-rank
supremum. Its denominator remains $r_j$ because $\kappa_\psi\ge1$.
The ratio is therefore at least $1+(n-1)\kappa_\psi$.
This and Eq.~\eqref{opt:eq:upper}
prove the finite case.

If the orthogonal stabilizer vectors fail to span $Q\mathcal H$,
choose a pure error state orthogonal to their span and use it at
every position. Every $r_i$ vanishes because $n\ge2$. The positivity
criterion rules out any finite ratio, including when there are no
orthogonal stabilizer vectors.

\subsection{Which states admit a finite factor?}
\label{app:cubic}

For a qubit, the unique ray orthogonal to a stabilizer ray is
itself a stabilizer ray. Thus no qubit magic target admits a finite
factor. For the qutrit target $D\ket+$ in App.~\ref{app:codes},
the computational amplitudes are nonzero. An overlap with any other
stabilizer ray is proportional to
$1+\omega^a\zeta+\omega^b\zeta^{-1}$, where
$\zeta=e^{2\pi i/9}$ and $\omega=\zeta^3$. Three unit complex numbers
sum to zero only if they are equally spaced on the unit circle.
The exponents here are distinct modulo three, so this cannot happen.

Let $d>3$ be prime, $\omega=e^{2\pi i/d}$, and
$\ket{M_d}=U\ket+$, with $U\ket x=\omega^{x^3}\ket x$.
Define
\begin{equation}
 S(c)\coloneqq\sum_{x\in\F_d}\omega^{x^3+cx}.
 \label{eq:cubic-sum}
\end{equation}
The sensitivity ratio of $\ket{M_d}$ evaluates to
\begin{equation}
 \kappa_{M_d}=
 \begin{cases}
  \infty,& d\equiv1\pmod3,\\[2pt]
  \displaystyle\frac{\max_{c\ne0}|S(c)|^2}{\min_{c\ne0}|S(c)|^2},
         &d\equiv2\pmod3 .
 \end{cases}
 \label{eq:cubic-k}
\end{equation}
Every computational stabilizer ray has nonzero overlap. All other
stabilizer states have amplitudes $d^{-1/2}\omega^{ax^2+bx}$
up to a common phase~\cite{Hostens2005}. Translating the summation
variable by $a/3$ reduces their overlaps to $S(-b-a^2/3)/d$
up to phase. Since $1+X+\cdots+X^{d-1}$ is the minimal polynomial of
$\omega$, a sum of $d$ powers of $\omega$ vanishes precisely when
each residue occurs once. Hence $S(c)=0$ exactly when $x^3+cx$
permutes $\F_d$.

For completeness, if $d=3j+1$, sum the $j$th powers of this
polynomial over the field. Only its leading monomial has positive
degree divisible by $d-1$, so the sum is $-1$ in $\F_d$.
A permutation would give zero. If $d=3j+2$, take the $(j+1)$st
powers. Only the term of degree $3j+1$ contributes and the sum is
$-(j+1)c$. Thus $c=0$ is necessary. It suffices because cubing
permutes the field in this case. There is now one orthogonal ray for
each $a$, with $b=-a^2/3$.

To optimize the test, set $V=UXU^\dagger$ with
$X\ket x=\ket{x+1}$. This Clifford fixes the target. Its orbit
$V^t\ket+$ has phase $x^3-(x-t)^3$ and exhausts the $d$ stabilizer
rays orthogonal to $\ket{M_d}$. Averaging any feasible test over this cyclic group preserves
both operator inequalities in Eq.~\eqref{opt:eq:primal}. The average
is proportional to $\sum_t V^t\op{+}V^{-t}$. In the eigenbasis
$UZ^k\ket+$ of $V$ this sum is diagonal, with entries
$|S(k)|^2/d$, since the eigenvalues of $V$ are distinct.
Only the $k=0$ entry vanishes, proving Eq.~\eqref{eq:cubic-k}.
For $d=5$ the four nonzero squared magnitudes are $5,5$ and
$(15\pm5\sqrt5)/2$. The ratio of the largest to the smallest is
$[(1+\sqrt5)/2]^4$. Direct evaluation of the same finite sums gives
$\kappa_{M_{11}}\simeq128.676$ and $\kappa_{M_{17}}\simeq1128.94$.

\subsection{Other examples with finite factors}
\label{sec:supp-other-examples}

For the qutrit Strange state
\begin{equation}
 \ket{\psi_3}=(\ket1-\ket2)/\sqrt2,
\end{equation}
the complement $Q/2$ is a stabilizer mixture. The construction
below verifies this explicitly. Consequently
\begin{equation}
 C_n^\star(\psi_3;\delta)=n.
\end{equation}
\begin{proposition}
For every odd prime $d\ge5$, the target
\begin{equation}
 \ket{\psi_d}=(\ket1-\ket{-1})/\sqrt2
\end{equation}
has $\kappa_{\psi_d}=2$, and hence
\begin{equation}
 C_n^\star(\psi_d;\delta)=2n-1.
\end{equation}
\end{proposition}

\begin{proof}
Use labels in $\F_d$, and let $\omega=e^{2\pi i/d}$.
The one-qudit stabilizer vectors orthogonal to $\psi_d$ are
precisely
\begin{equation}
 \ket x\quad(x\ne\pm1),\qquad
 \ket{s_a}=d^{-1/2}\sum_{x\in\F_d}\omega^{ax^2}\ket x
       \quad(a\in\F_d).
\end{equation}
Indeed the general noncomputational stabilizer vector has phases
$ax^2+bx$. Its amplitudes at $1$ and $-1$ agree exactly
when $b=0$. The standard stabilizer description is recalled in
Ref.~\cite{Hostens2005}. The target is nonstabilizer, since its
computational support has size two rather than one or $d$. Define
\begin{equation}
 u=(\ket1+\ket{-1})/\sqrt2,\qquad
 v_\pm=(\ket2\pm\ket{-2})/\sqrt2.
\end{equation}
For each allowed projector, and therefore for every
$E\in\mathcal C_{\psi_d}$,
\begin{equation}
 \bra{v_+}E\ket{v_+}
 =\bra uE\ket u+\bra{v_-}E\ket{v_-}.
 \label{opt:eq:witness}
\end{equation}
For a quadratic-phase vector, the squared overlaps with $u$
and $v_+$ are $2/d$, and the overlap with $v_-$ is zero.
For a computational generator, the two $v$ expectations agree
and the $u$ expectation vanishes.
Thus $E\succeq Q$ forces
$\bra{v_+}E\ket{v_+}\ge2$, proving $\kappa_{\psi_d}\ge2$. A matching cone element is
\begin{equation}
 T=\frac12\sum_{a\in\F_d}\op{s_a}
   +\frac12\op0
   +\sum_{x\notin\{0,1,-1\}}\op{x}.
 \label{opt:eq:explicitT}
\end{equation}
The identity
\begin{equation}
 \sum_{a\in\F_d}\omega^{a(x^2-y^2)}
 =d\,\mathbf 1_{x^2=y^2}
\end{equation}
shows that $T$ annihilates $\psi_d$. Its eigenvalue is one
on $\ket0$, on $u$, and on the antisymmetric vector for each
other pair $\{x,-x\}$. It is two on the symmetric vector for
each other pair. Thus $Q\preceq T\preceq2Q$.
An explicit dual pair is
\begin{equation}
 a=(\op u+\op{v_-})/2,\qquad b=\op{v_+},
\end{equation}
for which Eq.~\eqref{opt:eq:witness} gives the factor two exactly.
\end{proof}

In dimension three there is no other pair $\{x,-x\}$, and
Eq.~\eqref{opt:eq:explicitT} equals $Q$. This proves the qutrit
claim above. For two inputs, the exact factors are therefore
two for this qutrit target and three for this family in higher
prime dimensions. 

\subsection{The cost in acceptance probability}
\label{sec:supp-pcost}

\begin{theorem}[Success probability and identical inputs]
\label{opt:thm:success}
Any fixed stabilizer protocol with a finite worst-case ratio in the setting of
Eq.~\eqref{opt:eq:task} has, on identical isotropic inputs
\begin{equation}
 \rho(p)=(1-p)\Pi+pQ/(d-1),
\end{equation}
acceptance probability
\begin{equation}
 p_{\mathrm{acc}}(p)=c\,p^{n-1}+b\,p^n,\qquad
 c>0,\quad b\ge0,\quad c+b\le1.
 \label{opt:eq:successform}
\end{equation}
In particular,
\begin{equation}
 p_{\mathrm{acc}}(p)\le p^{n-1},\qquad
 p_{\mathrm{acc}}(p)=\Theta(p^{n-1})\quad(p\downarrow0).
 \label{opt:eq:successbound}
\end{equation}
For sufficiently small $p>0$, the map also has
$p_{\mathrm{out}}(p)\ge p$.
\end{theorem}

\begin{proof}
Every branch retaining an input tests exactly $n-1$ other
inputs against orthogonal stabilizer vectors. Its acceptance is
therefore proportional to $p^{n-1}$. Every preparation branch
tests all $n$ inputs and contributes a nonnegative multiple of
$p^n$. At least one retaining branch is present. This proves
the form with $c>0,b\ge0$.

Trace nonincrease applies to the physical input
$[Q/(d-1)]^{\otimes n}$, even though it need not belong to
the promised input domain. Evaluating at $p=1$ gives
$c+b\le1$. Equation~\eqref{opt:eq:successbound} follows.

Let $h$ be the preparation coefficient weighted by the
output error. Then $h\ge p_{\STAB}(\psi)b$, and retaining
branches have error $p$. Consequently
\begin{equation}
 p_{\mathrm{out}}(p)
 =p\,\frac{c+h}{c+bp}\ge p
 \quad\text{if }0<p<p_{\STAB}(\psi).
\end{equation}
\end{proof}

The randomized protocol of Sec.~\ref{opt:thm:main} tests $n-1$ inputs.
Each test has flag probability $p/(d-1)$, so the protocol achieves
\begin{equation}
 p_{\mathrm{acc}}(p)=\left(\frac{p}{d-1}\right)^{n-1}
\end{equation}
on these inputs and leaves their error unchanged. It therefore attains the
scaling exponent in Eq.~\eqref{opt:eq:successbound} without optimizing the
prefactor. A finite-factor guarantee consequently precludes a positive
acceptance limit as $p\to0$.

\subsection{Structure of accepted stabilizer branches}
\label{opt:app:branches}

Refine the protocol by recording all classical choices,
Pauli outcomes, and computational-basis outcomes of discarded
registers. Resolve mixed stabilizer ancillas into pure ones.
Each nonzero refined Kraus operator has a pure stabilizer Choi
vector
\begin{equation}
 \ket{C_K}=\frac1{\sqrt{c_K}}\sum_x\ket x_A K\ket x,
 \qquad c_K=\Tr(K^\dagger K).
\end{equation}
The vector is obtained by acting on halves of stabilizer
Bell pairs. Clifford operations and nonzero Pauli outcomes
preserve pure stabilizer states \cite{Hostens2005}.
For fixed input and output dimensions the set of stabilizer
projectors is finite. Its convex hull is closed, so this
finite Choi decomposition also covers mixtures and nonzero
limits of accepted maps.

For a subsystem $B$, its reduced Choi state is a normalized
stabilizer-code projector. This follows by tracing the
stabilizer expansion. Only group elements supported on $B$
remain. Any one-qudit marginal is therefore either
maximally mixed or a pure stabilizer state.

If $K\Pi_j=0$, the marginal on reference $A_j$ has zero
overlap with $\psi^*$. It cannot be maximally mixed.
It is consequently a pure stabilizer state $s_j^*$
orthogonal to $\psi^*$, and factors from the Choi vector.
This gives a bra $\bra{s_j}$ in $K$.
If this holds for every $j$, the remaining output vector
is stabilizer, proving Eq.~\eqref{opt:eq:prepare}.

Otherwise choose $i$ with $K\Pi_i\ne0$. Let $R_i$ be
the Choi state reduced to $A_i$ and output $O$.
Conditioning $A_i$ on $\psi^*$ gives a nonzero
operator proportional to $K\Pi_iK^\dagger$, which must
have pure nonstabilizer output by Eq.~\eqref{opt:eq:ideal}.
Consider the local Pauli labels at $A_i$ of stabilizers
supported on $A_iO$.

If those labels span at most one dimension of $\F_d^2$,
they commute in a stabilizer eigenbasis $\{\ket a\}$.
Then $R_i=\sum_a\op a\otimes D_a$.
To see that each normalized nonzero $D_a$ is a stabilizer mixture,
measure $A_i$ in that basis and resolve the remaining
reference trace into computational-basis outcomes.
Conditioning on $\psi^*$ gives a nonnegative mixture of
these operators, and therefore cannot yield a pure magic
state.

The local labels must span two dimensions. Products and
powers give stabilizers $X_i\otimes U$ and $Z_i\otimes W$.
Their commutation makes the output labels a symplectic
pair with the opposite commutation phase. An output
Clifford takes them to $X_i\otimes X_O$ and
$Z_i\otimes Z_O^{-1}$, including phases.
The common fixed state on $A_iO$ is a Bell state.
It factors from the Choi vector. Thus the decoded
operator is proportional to $I_{i\to O}\otimes L$.

For $j\ne i$, a nonzero $K\Pi_j$ would now have rank
$d$, since it is the tensor product of an identity and a nonzero
linear functional. Equation~\eqref{opt:eq:ideal}
limits that rank to one. Hence $K\Pi_j=0$, so every other
input reference factors as described above.
Undoing the output Clifford gives Eq.~\eqref{opt:eq:route}.
Its action on ideal input $i$ requires $U_i\psi$
to equal $\psi$ up to phase. A retained input is unique,
since all the other input references have pure marginals.
This proves Lemma~\ref{opt:lem:branches}.

\section{Guarantees with a bounded spread}
\label{sec:spread}

Bounding the multiplicative spread between the largest and smallest input error
rates removes the qubit divergence of Theorem~\ref{thm:optimal}. At fixed spread, a suppression order $D_n\ge2$ guarantees improvement
over the cleanest input for sufficiently small errors. Fix $n \ge 2$
and the qubit target $\ket{T} \coloneqq (\ket{0}+e^{i\pi/4}\ket{1})/\sqrt{2}$,
and write $C_n(r,\delta)$ for the optimal worst-case ratio in
Eq.~\eqref{opt:eq:task} restricted to batches obeying $p_{\max} \le r p_{\min}$ ($1 \le r < \infty$) and
$p_{\max} \le \delta$ ($0 < \delta < 1$, including $p_{\max} = \delta$ by
continuity), where one fixed protocol knows $(r,\delta)$ without receiving
estimates of individual infidelities. Section~\ref{sec:spread-reductions}
reduces arbitrary coherent inputs and protocols to permutation-symmetric
classical phase-flip maps. Section~\ref{app:trees} enumerates the stabilizer
decision trees, and Sec.~\ref{app:spread-exact} gives a finite semidefinite
test at fixed factor $C$ and acceptance floor.
Section~\ref{app:spread-limit} proves the small-$\delta$ scaling of
Theorem~\ref{thm:spread}, and Sec.~\ref{app:two} solves $n = 2$ exactly.
Section~\ref{app:qudit-spread} extends the finite test to prime-dimensional
cubic-phase states.

\subsection{Two reductions that preserve the guarantee}
\label{sec:spread-reductions}

Two symmetry operations simplify both the input states and the protocol without
weakening any worst-case guarantee. The Clifford gate $J \coloneqq (X+Y)/\sqrt{2}$
has eigenstates $\ket{T}$ and $Z\ket{T}$, so averaging each input independently
over $\{I, J\}$ preserves every error rate $p_j$ while erasing all off-diagonal
coherences in the $\{\ket{T}, Z\ket{T}\}$ basis; because these diagonalized
states already belong to the allowed uncertainty set, optimizing over diagonal
phase-flip inputs is exact even when the raw inputs carry coherent errors.
Randomly permuting the $n$ input slots likewise preserves any uniform factor
$C$ (since $N \le C p_{\min} A$ is linear in the accepted map at fixed inputs)
as well as any required acceptance floor.

Conditioning a permutation-averaged protocol on the number of input phase flips
expresses both acceptance and error probabilities as elementary symmetric sums.
Let $a_w$ and $b_w$ denote the protocol's acceptance probability and joint
accepted-error probability on a uniformly chosen pattern of $w$ phase flips
applied to $\ket{T}^{\otimes n}$, satisfying $0 \le b_w \le a_w \le 1$. Writing
$e_w$ for the degree-$w$ elementary symmetric polynomial ($e_0 \coloneqq 1$) and
$z_j \coloneqq p_j/(1-p_j)$ yields
\begin{equation}
 A = \prod_{j=1}^n (1-p_j)\sum_{w=0}^n a_w e_w(\bm{z}), \qquad
 N = \prod_{j=1}^n (1-p_j)\sum_{w=0}^n b_w e_w(\bm{z}),
 \label{eq:spread-enum}
\end{equation}
which shows that $A$ and $N$ are each affine in every individual rate $p_j$ when
the remaining rates are held fixed.

\subsection{A finite set of physical protocols}
\label{app:trees}

Capturing achievable acceptance rates as well as output ratios requires tracking
complete physical protocols rather than isolated postselected branches. A finite
enumeration follows from the stabilizer normal form~\cite{Heimendahl2022}:
starting from $n$ logical qubits, each node in a decision tree either rejects or
measures a nonidentity logical Pauli operator and branches across its two
outcomes, reducing the number of free logical qubits by one at each measurement.
Once one logical qubit remains, a leaf may apply a one-qubit Clifford gate
and emit that qubit; once zero logical qubits remain, a leaf may emit a pure
stabilizer state. A leaf may always reject.

Extra stabilizer ancillas add no power beyond convex mixtures of these finite
decision trees. Absorbing intermediate Clifford circuits into an encoding
isometry, any measured Pauli $P$ that anticommutes with a code stabilizer $G$
produces a uniform outcome whose normalized post-measurement action
$(I \pm P)/\sqrt{2}$ coincides on the code space with the Clifford unitary
$(I \pm PG)/\sqrt{2}$, replaceable by a classical coin flip and an updated
encoding. Every commuting Pauli measurement either yields a fixed sign or
measures a nontrivial logical Pauli, and every discarded register can be
measured in the computational basis so that each accepted leaf maps the
surviving one- or two-dimensional logical space isometrically onto the output
qubit as a stabilizer preparation or Clifford gate. Sampling all classical
choices upfront expresses any stabilizer protocol as a mixture of these
trees. Compactness of the finite simplex also covers limits of protocols.
Removing any weight on the all-reject tree and renormalizing preserves the
conditional error and can only increase acceptance. After twirling and
permutation averaging, index the remaining trees by $B$. Evaluating each tree
on all $2^n$ fault patterns gives its coefficients $(a_w,b_w)$ in
Eq.~\eqref{eq:spread-enum}.

\subsection{An exact finite test with an acceptance requirement}
\label{app:spread-exact}

Separate affinity reduces the infinite uncertainty domain to two families of $n$ univariate
polynomial inequalities parameterized by the minimum error $s \coloneqq p_{\min}$.
A factor $C$ and acceptance floor $\eta$ are jointly achievable if and only if
some probability distribution over the nonzero trees $B$ produces averaged maps
$A$ and $N$ satisfying, with $u \coloneqq \min(rs, \delta)$,
\begin{equation}
 \begin{split}
 A(\bm{v}_\ell) &\ge \eta, \qquad C s A(\bm{v}_\ell) - N(\bm{v}_\ell) \ge 0,\\
 \bm{v}_\ell &\coloneqq \bigl(s^{\times \ell}, u^{\times(n-\ell)}\bigr), \quad
 1 \le \ell \le n, \quad 0 \le s \le \delta .
 \end{split}
 \label{eq:spread-test}
\end{equation}
At any fixed $s \in (0,\delta]$, holding one coordinate equal to $s$ while the
remaining $n-1$ coordinates vary over $[s,u]$ forces both affine expressions to
attain their minima at corner tuples, which permutation symmetry collapses to
the $n$ vectors $\bm{v}_\ell$ (with $s = 0$ included by continuity, and nonzero
maps still accepting all full-rank batches when $\eta = 0$).

On each subinterval $[0, \delta/r]$ and $[\delta/r, \delta]$, the quantities
$A(\bm{v}_\ell) - \eta$ and $Cs A(\bm{v}_\ell) - N(\bm{v}_\ell)$ are univariate
polynomials in $s$ of degree at most $n + 1$ whose coefficients depend linearly
on the tree weights at fixed $C$. At $r=1$, the second interval reduces to
the point $s=\delta$. A specified mixture can be checked at endpoints and
stationary points. Optimizing over the tree weights at fixed $C$ reduces to
an SDP via univariate sum-of-squares representations. On an interval $[a,b]$
with $a<b$, any nonnegative polynomial has the form
$\sigma_0(s) + (s-a)(b-s)\sigma_1(s)$ at even degree bound $2m$ (with
$\deg\sigma_0 \le 2m$, $\deg\sigma_1 \le 2m-2$) or
$(s-a)\sigma_0(s) + (b-s)\sigma_1(s)$ at odd degree bound $2m+1$ (with
$\deg\sigma_0, \deg\sigma_1 \le 2m$), where $\sigma_0, \sigma_1$ are sums of
squares. Necessity follows by substituting $s = (a + b y^2)/(1 + y^2)$,
multiplying by $(1+y^2)$ raised to the degree bound to obtain a nonnegative polynomial on
$\mathbb{R}$ (a sum of two squares by pairing conjugate roots), symmetrizing
across $\pm y$ to separate even and odd powers, and inverting the substitution;
expressing $\sigma_0, \sigma_1$ via positive semidefinite Gram matrices makes
maximizing $\eta$ at fixed $C$ an exact SDP, while monotone bisection minimizes
$C$ at fixed $\eta$. Although the number of measurement trees grows too rapidly
to enumerate exhaustively at $n=15$, this SDP provides an exact finite
characterization.

\subsection{The sharp small-error limit}
\label{app:spread-limit}

For small $\delta$, each nonzero tree $B$ is governed by its lowest
accepted fault weight $j$ ($a_j > 0$) and lowest harmful fault weight $k$
($b_k > 0$). Feeding the maximally mixed input produces a stabilizer mixture
upon acceptance, so some $b_k > 0$. To exclude $j=n$, let $E$ be the
nonzero acceptance effect. Its normalized transpose $E^{\mathsf T}/\Tr E$
is a stabilizer mixture, since it is a marginal of the normalized Choi state.
If $j=n$, positivity would force $E$ to be supported solely on
$(Z\ket{T})^{\otimes n}$, whose complex conjugate is a pure magic state.

Finally, if $k=n$ and $j<n$, then $N=b_n\prod_{m=1}^n p_m$. Choose a
minimum-error site and any set $S$ of $j$ other sites. Permutation averaging
gives $A\ge a_j 2^{-(n-j)}\prod_{m\in S}p_m$ throughout $(0,1/2)^n$.
Thus $N/(p_{\min}A)$ would be uniformly bounded even without a spread
restriction, contradicting Theorem~\ref{thm:optimal} after twirling.
Every nonzero tree therefore obeys $0 \le j \le k \le n - 1$.

Define $D_n \coloneqq \max_B (k - j) \ge 1$, attaining at least $1$ by keeping
one input. This difference equals the largest possible minimum harmful weight
among protocols that accept $\ket{T}^{\otimes n}$ with positive probability.
Following the clean-acceptance reduction of
Ref.~\cite{Balada2026}, given any tree with $j > 0$, apply a $j$-flip pattern that the tree
accepts with positive probability before running the tree. The modified tree
accepts ideal inputs, and fewer than $k-j$ additional flips cannot cause an
accepted error. Conversely, a protocol accepting ideal inputs contains a
positive-weight tree with $j=0$. Its harmful contributions cannot cancel
because all joint accepted-error probabilities are nonnegative. This gives
the input-fault-tolerance order of Ref.~\cite{Balada2026}.

Define $L_w(x) \coloneqq \binom{n-1}{w} + x\binom{n-1}{w-1}$, treating
out-of-range binomial coefficients as zero. At fixed $n$, uniformly across all
$1 \le r < \infty$, the optimal factor obeys
\begin{equation}
 C_n(r,\delta) = r\delta^{D_n-1}
 \left[\min_{B:\,k-j=D_n}
 \frac{b_k L_k(1/r)}{a_j L_j(1/r)}\right]
 \bigl[1 + O_n(\delta)\bigr] .
 \label{eq:spread-leading}
\end{equation}
Moreover, whenever $D_n \ge 2$, there exists a threshold $\delta_n > 0$
independent of $r$ such that throughout $0 < \delta < \delta_n$,
\begin{equation}
 C_n(r,\delta) =
 \min_{B:\,k-j=D_n}
 \frac{N_B(\delta/r,\delta,\delta,\ldots,\delta)}
      {(\delta/r)A_B(\delta/r,\delta,\delta,\ldots,\delta)} .
 \label{eq:spread-corner}
\end{equation}
At the extreme batch in Eq.~\eqref{eq:spread-corner}, an attaining tree accepts
with probability $a_j\delta^j L_j(1/r)[1 + O_n(\delta)]$; when $j > 0$, the
prefixed $j$-flip modification achieves the same $r\delta^{D_n-1}$ scaling with
acceptance bounded away from zero.

\begin{proof}
Any convex mixture of trees has conditional output error equal to an
acceptance-weighted average of its component tree errors at each input tuple.
Evaluating at $(\delta/r, \delta, \delta, \ldots, \delta)$ therefore
lower-bounds any mixture by the best individual tree there, and expanding
Eq.~\eqref{eq:spread-enum} at that tuple produces the bracketed ratio of
Eq.~\eqref{eq:spread-leading} with $k - j$ in place of $D_n$. Because
$j, k \le n - 1$, every tree's leading prefactor stays bounded above and bounded
away from zero uniformly across $1/r \in [0,1]$, so finiteness of the tree list
restricts minimizers at small $\delta$ (uniformly in $r$) to trees satisfying
$k - j = D_n$.

Verifying that $\ell = 1$ in Eq.~\eqref{eq:spread-test} maximizes the error
ratio of every such tree (to leading order when $D_n = 1$ and exactly when
$D_n \ge 2$) reduces to a two-variable scaling form. Put $x \coloneqq s/u \in (0,1]$
and $\bm{y}_\ell \coloneqq (x^{\times \ell}, 1^{\times(n-\ell)})$, so that
\begin{equation}
 \frac{N_B(u\bm{y}_\ell)}{A_B(u\bm{y}_\ell)}
   = u^{k-j} F_\ell(u,x), \qquad
 F_\ell(0,x) \coloneqq \frac{b_k e_k(\bm{y}_\ell)}{a_j e_j(\bm{y}_\ell)} .
 \label{eq:spread-Fdef}
\end{equation}
Factoring $u^j x^{\max(0, j-n+\ell)}$ from $A_B$ and $u^k x^{\max(0, k-n+\ell)}$
from $N_B$ leaves a positive polynomial denominator at $u = 0$ across
$x \in [0,1]$ and no negative powers of $x$, so $F_\ell(u,x)$ extends smoothly
to $u = 0$ and $x \in [0,1]$.

Whenever $k > j$ and $x > 0$, the ratio $e_k/e_j$ increases strictly with each
coordinate because its partial derivative has the sign of
$e_{k-1}e_j - e_k e_{j-1}$ on the remaining coordinates, which is positive by
Newton's inequalities ($e_{-1} \coloneqq 0$). Consequently
$F_1(0,x) > F_\ell(0,x)$ for every $\ell > 1$ and $x \in (0,1)$. At $x = 0$,
set $m \coloneqq n - \ell$. The limit of $e_k/e_j$ equals
$\binom{m}{k}/\binom{m}{j}$ if $m \ge k$ and zero otherwise. This ratio
increases strictly with $m$ for $m\ge k$, preserving
$F_1(0,0) > F_\ell(0,0)$. At $x = 1$, $F_1(u,1) = F_\ell(u,1)$ for all $u$,
while $\partial_x[F_1(0,x) - F_\ell(0,x)]|_{x=1} < 0$ by the same coordinate
derivative; dividing $F_1 - F_\ell$ by $1 - x$ and invoking compactness yields
$F_1(u,x) \ge F_\ell(u,x)$ uniformly at small $u$.

Maximizing $u^{k-j-1} F_1(u,x)/x$ over $(u,s)$ completes the argument. In the
regime $u = \delta$ with $x \in [1/r, 1]$, $F_1(0,x)$ is proportional to
$L_k(x)/L_j(x)$. Write these two linear polynomials as $a+bx$
and $c+ex$, respectively. Here $a,c>0$ because $j,k<n$, and $b,e\ge0$.
The numerator of $x\partial_x F_1(0,x)-F_1(0,x)$ is proportional to
$-ac-2aex-bex^2<0$. The sign persists for all $x\in[0,1]$ at
sufficiently small $u$ by compactness. Hence $x=1/r$ maximizes the ratio. In the regime $u = rs$ with $x = 1/r$ fixed, if $k - j \ge 2$,
positivity of $F_1(0,1/r)$ and bounded derivatives make $u^{k-j-1}F_1(u,1/r)$
increase strictly with $u$ up to $u = \delta$, whereas if $k - j = 1$, its value
across $u \in (0,\delta]$ differs from $u = \delta$ only by relative order
$O_n(\delta)$. Optimizing over trees $B$ establishes both
Eqs.~\eqref{eq:spread-leading} and \eqref{eq:spread-corner}.
\end{proof}

\paragraph*{What a fixed success requirement costs.}
The penalty of unequal inputs separates cleanly from the cost of requiring
a protocol to pass often. Write $D=D_n$. Among trees with $a_0>0$
and $b_w=0$ for $w<D$, let $\eta_D$ be the largest $a_0$.
It is positive by the definition of $D$. Fix $0<\eta<\eta_D$ and
require $A\ge\eta$ on every promised batch. Denote the resulting
optimum by $C_{n,\eta}$. Then, uniformly for finite $r\ge1$,
\begin{equation}
 \frac{C_{n,\eta}(r,\delta)}{C_{n,\eta}(1,\delta)}
   =\frac{(n-D)r+D}{n}\,[1+O_{n,\eta}(\delta)] .
\end{equation}
Thus the relative penalty for unequal rates depends only on the
block size and the suppression order. The absolute coefficient can
depend on the required acceptance. More precisely, let
\begin{equation}
 b_*=\min\left\{\frac{\bar b_D}{\bar a_0}:
      \bar a_0\ge\eta\right\},
 \qquad
 C_{n,\eta}(r,\delta)
 =r\delta^{D-1} L_D(1/r)\,[b_*+O_{n,\eta}(\delta)] ,
\end{equation}
where bars denote averages over a probability distribution on the
trees just specified. Every such tree has $b_D>0$. At most two trees suffice.
A ratio with positive denominator attains its minimum at a vertex
of the simplex cut by one inequality.

For the upper bound, mix a minimizing distribution with weight
$O_{n,\eta}(\delta)$ of a tree attaining $\eta_D$, enough to make
$\bar a_0\ge\eta+n\delta$. The probability of any input fault is at
most $n\delta$, so this ensures the floor for every batch. The
weight-$D$ contribution then gives the displayed upper bound by
Eq.~\eqref{eq:spread-enum}. In detail, at minimum error $s$ the sum
of products over $D$-site subsets is at most
$u^D L_D(s/u)$ with $u=\min(rs,\delta)$. Dividing by $s$ gives
its maximum at $s=\delta/r$. Higher weights add a relative
$O_n(\delta)$ uniformly, since each extra rate is at most $\delta$ and the minimizing
mixture has $\bar b_D/\bar a_0$ bounded away from zero.

Conversely, consider a mixture achieving the optimum, which exists
by compactness and the positive floor. It has $\bar a_0\ge\eta$ by
continuity and $N=O_{n,\eta}(\delta^D)$ on the extreme batch.
Any tree with $k<D$ contributes at least a positive constant times
$\delta^k$ there, uniformly in $r$, since $k<n$. The combined
weight of such trees is therefore $O_{n,\eta}(\delta)$. Remove
them and all trees with $a_0=0$. The remaining mass is at least
$\eta-O_{n,\eta}(\delta)$. After renormalization its ideal acceptance
is at least $\eta-O_{n,\eta}(\delta)$. Mixing in at most
$O_{n,\eta}(\delta)$ of the tree attaining $\eta_D$ restores
$\bar a_0\ge\eta$. Thus the original mixture's ratio
$\bar b_D/\bar a_0$ was at least $b_*-O_{n,\eta}(\delta)$,
since removing trees with zero ideal acceptance can only lower
that ratio and the other discarded weights sum to $O_{n,\eta}(\delta)$.
Keeping only weight $D$ in the original numerator and using
$A=\bar a_0+O_n(\delta)$ proves the lower bound.
Taking the ratio at $r$ and at $1$ gives the stated penalty.
The proof needs strict slack $\eta<\eta_D$. It makes no assertion
at the boundary. For $\eta>\eta_D$ the same removal argument rules
out order $D$.

\paragraph*{Nine inputs.}
The exclusion of quadratic $T$ distillation with eight or fewer inputs
and the nine-input example of Balada Gaggioli and Mare\v{c}ek
\cite{Balada2026} imply $D_n=1$ for $2\le n\le8$ and $D_9=2$.
Indeed, an order-three protocol on nine inputs would still be
quadratic after replacing one input by $I/2$, a uniform mixture of
the ideal and flipped states. This is the order reduction of
Ref.~\cite{Balada2026}.

The same observation rules out a vanishing ideal acceptance for
\emph{any} nine-input tree of optimal order. If $j>0$, supply $I/2$
at the $j$ positions of one accepted weight-$j$ pattern. The resulting
protocol accepts ideal inputs on the other $9-j$ sites, and fewer
than $k-j=2$ faults on them cannot be harmful. Here $j\le6$
because $k\le8$. This contradicts the
eight-input exclusion. Thus every minimizing tree in
Eq.~\eqref{eq:spread-corner} has $j=0$. Its acceptance is bounded
away from zero uniformly in $r$ and sufficiently small $\delta$,
by finiteness. Even without specifying a floor, the ratio
$C_9(r,\delta)/C_9(1,\delta)$ is consequently
$(7r+2)[1+O_9(\delta)]/9$. The explicit nine-input projection
in Ref.~\cite{Balada2026} has $a_0=1/128$ and equal-rate output
error $(27/2)p^2+O(p^3)$. After randomizing input order it gives
worst-case ratio $(3/2)(7r+2)\delta[1+O(\delta)]$ and acceptance
at least $(1-\delta)^9/128$. The optimal absolute coefficient remains undetermined.

\subsection{The optimum for two inputs}
\label{app:two}

At $n = 2$, no stabilizer measurement can improve upon random input selection:
$C_2(r,\delta) = (1 + r)/2$ across every $0 < \delta < 1$, attained with unit
acceptance by outputting a uniformly chosen input. Even when arbitrary
postselection is permitted, any finite-ratio map accepting $\ket{T}^{\otimes 2}$
with positive probability must output $\ket{T}$ on every accepted branch that
triggers on $\ket{T}^{\otimes 2}$. Stabilizer-preparation leaves fail
immediately, and in the tree decomposition of Sec.~\ref{app:trees} any
one-qubit Pauli measurement simply discards one input and applies a
$\ket{T}$-preserving Clifford to the survivor; the sole remaining candidate
measures a weight-two Pauli operator and decodes the surviving qubit.

Measuring a weight-two Pauli operator on $\ket{T}^{\otimes 2}$, however, can
never produce a state Clifford-equivalent to $\ket{T}$. Choosing local Clifford
frames that map the measured operator to $Z \otimes Z$ (absorbing any sign into
the second qubit's frame), each input's Bloch vector is a permutation of
$(0, \pm 1/\sqrt{2}, \pm 1/\sqrt{2})$. Denoting the two $Z$ expectations by
$z_1, z_2$ and each complex transverse expectation $\langle X\rangle + i\langle Y\rangle$
by $t_1, t_2$, projecting onto $Z \otimes Z = +1$ produces a decoded state with
longitudinal component $(z_1 + z_2)/(1 + z_1 z_2)$ and transverse component
$t_1 t_2/(1 + z_1 z_2)$. If $z_1 = z_2 = 0$, the transverse phase is a multiple
of $\pi/2$, giving a stabilizer state. If exactly one $z_j$ vanishes, all three
Bloch components are nonzero. If neither vanishes, the longitudinal magnitude
is $2\sqrt{2}/3$ or $0$ and the transverse phase is a multiple of $\pi/2$.
None of these states is Clifford-equivalent to $\ket{T}$.

Both outcomes of the first nontrivial Pauli measurement have positive
probability on $\ket{T}^{\otimes 2}$. Thus any branch that outputs a qubit immediately after that
measurement also has positive probability on ideal inputs. A protocol
rejecting the ideal pair must either reject or measure the remaining
logical qubit as well. Any accepted output is then a stabilizer mixture,
giving an infinite ratio. For a finite-ratio protocol, the accepted leaves on
$\ket{T}^{\otimes 2}$
retain inputs~$1$ and~$2$ with respective ideal weights $w_1,w_2\ge0$
and $w_1+w_2>0$. At fixed $r$, their acceptance weights change by
$O(s)$ on the batch $(s,rs)$. The retained state is untouched up to
a target-preserving Clifford. Other leaves add nonnegative joint error
and at most $O(s)$ acceptance. Hence
$\liminf_{s\downarrow0}p_{\mathrm{out}}(s,rs)/s\ge
(w_1+r w_2)/(w_1+w_2)$. Averaging over the two input orders
and taking $s \downarrow 0$ gives $C_2(r,\delta) \ge (1+r)/2$.

\subsection{Finite tests for prime-dimensional targets}
\label{app:qudit-spread}

The finite SDP characterization of Sec.~\ref{app:spread-exact} extends to the
prime-dimensional cubic-phase states $\ket{M_d}$ of App.~\ref{app:uniform}
without assuming symmetric probabilities across nonzero phase shifts. Decision
trees generalize directly to prime dimension $d$ with $d$ outcomes per logical
Pauli measurement. If a measured Pauli $P$ fails to commute with a code
stabilizer $G$, then $PG=\omega^k GP$ with $k\ne0$ in $\F_d$. Replacing
$G$ by $G^{-k^{-1}}$ preserves the stabilized code and gives the commutation
phase $\omega^{-1}$ of $X$ and $Z$. A Clifford frame maps this pair to $X$
and $Z$ on one ancilla qudit initialized in $\ket{0}$ independently of the
remaining code state. Measuring $X$ yields a uniform outcome while updating
only a known stabilizer factor.

Twirling each input independently over powers of the $\ket{M_d}$-preserving
Clifford $U X U^\dagger$ (whose $d$ eigenvalues are distinct) preserves every
$p_j$ while diagonalizing $\rho_j$ in the orthonormal basis
$\{Z^m\ket{M_d}\}_{m=0}^{d-1}$. At fixed $p_j$, the probabilities of the $d-1$
nonzero shifts vary over a simplex on which both inequalities in
Eq.~\eqref{eq:spread-test} are affine in each site's shift distribution. It
therefore suffices to test pure single-shift error assignments of weight $p_j$
across all $(d-1)^n$ shift combinations at each corner vector $\bm{v}_\ell$.
The inequalities use $A$ and $N$ before division, so continuity
extends them to boundary states even if acceptance vanishes there.
The same argument applies to the qutrit target $D\ket{+}$ in
App.~\ref{app:codes} with $D$ in place of $U$.

\section{Quality bounds and logical errors}
\label{sec:quality-bounds}

This appendix determines which inputs must be accurate to meet an absolute
output error budget $\varepsilon$ when zero error rates are permitted. A site
is called accurate (or clean) if its error is certified to be at most
$\varepsilon$, though other sites may also have small errors; in dimensions
$d>2$, equal probabilities across all nonzero phase shifts form an extra
assumption beyond coherence removal. Below, Sec.~\ref{sec:supp-order} derives
the output suppression order, Sec.~\ref{sec:supp-monotone} proves coordinate
monotonicity in every prime dimension, and Sec.~\ref{sec:supp-noisy-tol}
determines the noisy-input tolerance when logical errors avoid the clean set.

Let $H$ be a check matrix over the prime field $\F_d$, and let
$g$ be a logical row independent of its rows.
A phase-error pattern $e$ is accepted when $He=0$, and produces
a nonzero logical phase when $g\cdot e\ne0$.
At coordinate $i$, the phase label is zero with probability $1-p_i$
and each nonzero label occurs with probability $p_i/(d-1)$.
The magic states $Z^a\ket M$ are orthogonal for every gate-state target
used here, so the conditional logical-error probability equals the
target infidelity.

Write
\begin{equation}
 w(e;\bm p)=\prod_{i:e_i=0}(1-p_i)
          \prod_{i:e_i\ne0}\frac{p_i}{d-1},\qquad
 A=\sum_{He=0}w(e;\bm p),\qquad
 N=\sum_{\substack{He=0\\g\cdot e\ne0}}w(e;\bm p).
\end{equation}
Write $B=A-N$ for the probability of accepting a correct logical state.
Let $S$ be the accurate sites and $U=S^c$ the remaining sites.
For $0<\varepsilon\le q<1$ define
\begin{equation}
 \mathcal B_\varepsilon(q)
 =[0,\varepsilon]^S\times[0,q]^U,\qquad
 G_\varepsilon(\bm p)=N(\bm p)-\varepsilon A(\bm p).
\end{equation}
The zero-error pattern gives $A>0$ on $[0,1)^n$.
The requirement $p_{\rm out}\le\varepsilon$ throughout the box
is therefore equivalent to $G_\varepsilon\le0$ there.
Both $A$ and $N$ are affine in each error probability separately.
Consequently
\begin{equation}
 \max_{\mathcal B_\varepsilon(q)}G_\varepsilon
 =\max_{\bm v\in\{0,\varepsilon\}^S
                    \times\{0,q\}^U}
               G_\varepsilon(\bm v).
 \label{eq:general-vertices}
\end{equation}
This test uses only the upper bounds on the two groups. It does not
require monotonicity or a lower bound on any input error.
When the budget holds at $q=\varepsilon>0$, define
\begin{equation}
 q_{\max}(\varepsilon;S)=
 \sup\left\{q\in[\varepsilon,1):
       \max_{\bm p\in\mathcal B_\varepsilon(q)}
       \frac{N(\bm p)}{A(\bm p)}\le\varepsilon\right\}.
 \label{eq:general-ceiling}
\end{equation}
The allowed input sets increase with $q$. A violation at one
ceiling therefore persists at every larger ceiling.

\subsection{The output suppression order}
\label{sec:supp-order}

Let
\begin{equation}
 \mathcal L=\{e:He=0,\ g\cdot e\ne0\},\qquad
 \nu(S)=\min_{e\in\mathcal L}|\supp(e)\cap S|.
\end{equation}
Assume $\mathcal L$ is nonempty.
Take $p_i=a_i\varepsilon$ on $S$, with fixed $a_i>0$,
and fixed noisy rates $p_i\in(0,1)$ on $U$.
Every logical pattern contributes a term whose first power of
$\varepsilon$ is its number of clean-site faults.
All these leading coefficients are nonnegative, and those attaining
$\nu(S)$ are positive. The zero-error pattern gives a positive
constant term in acceptance. Hence
\begin{equation}
 p_{\rm out}
 =c_S(\bm p_U,\bm a_S)\varepsilon^{\nu(S)}
  +O(\varepsilon^{\nu(S)+1}),\qquad c_S>0.
 \label{eq:general-order}
\end{equation}
For any fixed $0<q<1$, the worst output over
$\mathcal B_\varepsilon(q)$ is also
$\Theta(\varepsilon^{\nu(S)})$.
For the upper bound, each logical pattern needs at least
$\nu(S)$ clean faults, while
$A\ge(1-\varepsilon)^{|S|}(1-q)^{|U|}$.
The upper corner supplies a matching lower bound.

An error floor is absent exactly when every logical support meets $S$.
Equivalently,
\begin{equation}
 \begin{aligned}
 \nu(S)>0
 &\Longleftrightarrow \ker H_U\subseteq\ker g_U\\
 &\Longleftrightarrow g_U\in\operatorname{rowspan}H_U\\
 &\Longleftrightarrow
 \supp(g+h)\subseteq S\quad\text{for some }h\in\operatorname{rowspan}H.
 \end{aligned}
 \label{eq:general-support}
\end{equation}
The middle equivalence is the annihilator identity for a matrix kernel.
It is the Calderbank--Shor--Steane (CSS) form of the logical-support and cleaning
principle~\cite{BravyiTerhal2009}. In particular, the minimum clean count
is the minimum weight in the conjugate logical coset
$g+\operatorname{rowspan}H$.

If an adversary revokes the quality guarantee on at most $t$ coordinates
of $S$, then
\begin{equation}
 \min_{\substack{D\subseteq S\\|D|\le t}}\nu(S\setminus D)
 =\max\{\nu(S)-t,0\}.
 \label{eq:general-lost}
\end{equation}
For a fixed logical support, the adversary can remove up to $t$
of its clean coordinates. Minimizing over supports and revoked
coordinates in either order proves the identity.

\subsection{Coordinate monotonicity in every prime dimension}
\label{sec:supp-monotone}

\begin{proposition}
\label{prop:phase-monotonicity}
For the linear phase-error model above, $p_{\rm out}=N/A$ is
nondecreasing in each $p_i$ on $0\le p_i\le(d-1)/d$.
Therefore the largest output error on
$\mathcal B_\varepsilon(q)$, with $q\le(d-1)/d$, occurs at
$p_S=\varepsilon\bm1$, $p_U=q\bm1$.
\end{proposition}

\begin{proof}
For an odd prime $d$, let $L=\ker H$ and
$c_h(e)=\cos(2\pi h\cdot e/d)$.
The conditional distribution on $L$ is proportional to
\begin{equation}
 \exp\!\left(\sum_i J_i\sum_{a=1}^{d-1}c_{a b_i}(e)\right),
 \qquad
 J_i=\frac1d\log\frac{(d-1)(1-p_i)}{p_i}\ge0,
 \label{eq:general-couplings}
\end{equation}
where $b_i$ is the coordinate unit vector.
Indeed the inner cosine sum is $d-1$ when $e_i=0$ and
$-1$ otherwise. The correct logical probability is
\begin{equation}
 \frac BA=\frac1d\left[1+\sum_{a=1}^{d-1}\langle c_{ag}\rangle\right].
\end{equation}
Consider a distribution with weights
$w(e)=\exp(\sum_h K_h c_h(e))$, where all $K_h\ge0$,
and normalization $Z$.
For two independent samples $e,e'$, write
$e=u+v$, $e'=u-v$.
This is a bijection on $L^2$, since two is invertible in $\F_d$.
With $s_h(u)=\sin(2\pi h\cdot u/d)$, the covariance becomes
\begin{equation}
 \operatorname{Cov}(c_a,c_b)
 =\frac2{Z^2}
 \sum_{\{m_h\ge0\}}
 \left[\prod_h\frac{(2K_h)^{m_h}}{m_h!}\right]
 \left[\sum_{u\in L}s_a(u)s_b(u)
                         \prod_h c_h(u)^{m_h}\right]^2
 \ge0.
 \label{eq:general-covariance}
\end{equation}
This follows by expanding
$w(u+v)w(u-v)=\exp[2\sum_h K_hc_h(u)c_h(v)]$.
The expansion is absolutely convergent on the finite group.
It is the finite-group form of the Griffiths--Ginibre
correlation argument~\cite{Ginibre1970}.
Every derivative $\partial_{J_i}\langle c_{ag}\rangle$
is a sum of these nonnegative covariances.
Since $J_i$ decreases with $p_i$, $B/A$ decreases and
$p_{\rm out}=1-B/A$ increases.

For $d=2$, use the real characters
$\chi_h(e)=(-1)^{h\cdot e}$ and put $e'=e+w$.
At fixed $w$, the covariance numerator has the nonnegative
prefactor $[1-\chi_a(w)][1-\chi_b(w)]$ multiplying
\begin{equation}
 \sum_{e\in L}\chi_{a+b}(e)
 \prod_h[\cosh t_h+\chi_h(e)\sinh t_h],
 \qquad t_h=K_h[1+\chi_h(w)]\ge0.
\end{equation}
Its character expansion has nonnegative coefficients.
Each character sums to zero or $|L|$, proving the same covariance
inequality. Continuity extends both arguments to zero rates.
Acceptance stays positive throughout the stated cube.
\end{proof}

The acceptance probability also has a useful monotonicity property.
Replace $H$, if necessary, by a full-row-rank matrix with the same
row space. Let $r_H=\rank H$ and $z_i=1-dp_i/(d-1)$.
Character orthogonality gives
\begin{equation}
 A=d^{-r_H}\sum_{a\in\F_d^{r_H}}
              \prod_{i:(H^Ta)_i\ne0}z_i.
 \label{eq:general-acceptance}
\end{equation}
Every factor lies in $[0,1]$ on the stated cube. Thus $A$ is
nonincreasing in each input error. The upper corner is simultaneously
the largest conditional error and the smallest acceptance.

\subsection{Tolerance when some logical errors avoid the clean inputs}
\label{sec:supp-noisy-tol}

Define
\begin{equation}
 D_U\coloneqq\min\{\wt(e):e\in\mathcal L,\ \supp(e)\subseteq U\},
\end{equation}
setting $D_U=\infty$ if no such pattern exists. When $D_U<\infty$ and no
weight-one logical error exists, define
\begin{equation}
 C_U\coloneqq\frac{\#\{e\in\mathcal L:\ \supp(e)\subseteq U,\
                              \wt(e)=D_U\}}{(d-1)^{D_U}},
\end{equation}
so that the maximal noisy-input ceiling scales as
\begin{equation}
 q_{\max}(\varepsilon;S)
 =C_U^{-1/D_U}\varepsilon^{1/D_U}[1+o(1)].
 \label{eq:general-noisy-order}
\end{equation}
Ideal acceptance is one for the injection protocols considered here.
At the upper corner and $q=c\varepsilon^{1/D_U}$, the leading
noisy-only contribution is $C_Uq^{D_U}$. It is a uniform upper
bound on that leading contribution elsewhere in the box.
Contributions touching $S$ are
$O(\varepsilon q+\varepsilon^2)$, and higher noisy weights give
$O(q^{D_U+1})$, uniformly over the box. These terms are
$o(\varepsilon)$, while $A=1+o(1)$ uniformly.
The upper bound and its attainment at the corner prove
Eq.~\eqref{eq:general-noisy-order}.

When $D_U=\infty$, all logical errors contain a clean fault.
If every single fault is rejected, each harmful pattern also needs
a second fault. Uniformly for small $q\ge\varepsilon$ this gives
$N=O(\varepsilon q)$ and $A\ge(1-q)^n$. Choosing a sufficiently
small fixed $q>0$ therefore guarantees $p_{\rm out}\le\varepsilon$
for all sufficiently small $\varepsilon$. In particular the tolerable
ceiling stays bounded away from zero.

\section{Qubit Reed--Muller protocols}
\label{app:qrm-family}

Punctured first-order Reed--Muller codes define a family of $T$-state
distillation protocols on $n = 2^m - 1$ inputs ($m \ge 4$) whose heterogeneous
performance depends strongly on both the number and the geometric placement of
accurate inputs. Below, Sec.~\ref{sec:qrm-phys} specifies the physical injection
circuit and its weight-three logical triples, while Sec.~\ref{sec:qrm-exact}
derives closed character-sum formulas for heterogeneous error rates and the
unique homogeneous threshold. Section~\ref{sec:qrm-box} records coordinate
monotonicity on the uncertainty box; Sec.~\ref{sec:sharp15} proves the exact
best-input and critical-spread bounds ($r \le 346$ at $\delta = 1\%$) for the
$15$-to-$1$ protocol; Sec.~\ref{sec:qrm-hyper} derives the exact noisy-input
tolerance under hyperplane placement; and Sec.~\ref{sec:qrm-counts} establishes
the sharp clean-input counts $(n-1)/2$, $n-1$, and $n$.

\subsection{Physical protocol and logical errors}
\label{sec:qrm-phys}

The punctured first-order Reed--Muller family yields a $T$-state distillation
protocol at every $m \ge 4$, mapping $n = 2^m - 1$ inputs to one
output~\cite{BravyiKitaev2005,Anderson2014,Landahl2013}. Within this family, the
$15$-input block achieves the smallest leading cubic error prefactor, whereas
larger blocks reveal how noisy-input tolerances and clean-input counts scale
with $n$. Those larger $T$-state protocols differ from code constructions that
target finer $Z$-axis rotations~\cite{Landahl2013}.

Index the coordinates by the nonzero vectors of $\F_2^m$.
Let $H_m$ have those vectors as its columns, and set
\begin{equation}
 \mathcal C_m=\operatorname{rowspan}H_m,
 \qquad g=\bm1.
\end{equation}
The CSS code has $X$-stabilizers $X(c)$ for $c\in\mathcal C_m$
and $Z$-stabilizers $Z(z)$ for
$z\in(\mathcal C_m+\langle g\rangle)^\perp$.
It encodes one qubit, with basis
\begin{equation}
 \ket{0_L}=2^{-m/2}\sum_{c\in\mathcal C_m}\ket c,
 \qquad
 \ket{1_L}=2^{-m/2}\sum_{c\in\mathcal C_m}\ket{g+c}.
 \label{eq:qrm-logical-basis}
\end{equation}
Every nonzero word in $\mathcal C_m$ has weight $2^{m-1}$.
The words in $g+\mathcal C_m$ have weights $2^m-1$ or
$2^{m-1}-1$.
For $m\geq4$, every word of $\mathcal C_m$ has weight zero
modulo eight, and every word of $g+\mathcal C_m$ has weight seven
modulo eight. Therefore
\begin{equation}
 T^{\otimes n}\ket{0_L}=\ket{0_L},
 \qquad
 T^{\otimes n}\ket{1_L}=e^{-i\pi/4}\ket{1_L},
 \label{eq:qrm-transversal}
\end{equation}
where $T=\operatorname{diag}(1,e^{i\pi/4})$.
Thus transversal physical $T$ implements logical $T^\dagger$.
For a broader class of punctured codes see
Ref.~\cite{HastingsHaah2018}.

Prepare $\ket{+_L}$ using Clifford operations.
Inject the $n$ physical $T$ gates using the input magic states.
Measure the $X$-stabilizers and retain the trivial syndrome.
After decoding, apply the Clifford gate $\operatorname{diag}(1,i)$.
The ideal output is then $\ket T=T\ket+$.
For independent inputs
\begin{equation}
 \rho_i=(1-p_i)\ketbra TT+p_i Z\ketbra TT Z,
 \label{eq:qrm-input-noise}
\end{equation}
an input error produces the corresponding physical $Z$ error
in the injection circuit. A phase-error pattern $e$ is accepted
exactly when $H_me=0$. On an accepted pattern, its logical action
is nontrivial exactly when $g\cdot e=1$.
The final Clifford correction commutes with this logical $Z$ error.
Consequently the accepted-error description is
\begin{equation}
 \mathcal E_{\rm acc}=\ker H_m,
 \qquad
 \mathcal E_{\rm log}=\{e:H_me=0,\ g\cdot e=1\}.
 \label{eq:qrm-errors}
\end{equation}
The columns of $H_m$ are nonzero and distinct, so no error of
weight one or two is accepted. Every triple
$\{u,v,u+v\}$ is a logical error. The code therefore has
parameters $[[2^m-1,1,3]]$, with $X$-distance $2^{m-1}-1$.

\subsection{Exact error and acceptance formulas}
\label{sec:qrm-exact}

Put $z_i=1-2p_i$ and define
\begin{equation}
 \begin{aligned}
 A(\bm p)&=\frac1{2^m}\sum_{c\in\mathcal C_m}
                   \prod_i z_i^{c_i},\\
 K(\bm p)&=\frac1{2^m}\sum_{c\in g+\mathcal C_m}
                   \prod_i z_i^{c_i}.
 \end{aligned}
 \label{eq:qrm-transforms}
\end{equation}
Character orthogonality gives the acceptance probability $A$ and
\begin{equation}
 N(\bm p)=\frac{A(\bm p)-K(\bm p)}2,
 \qquad
 p_{\rm out}=\frac12\left(1-\frac{K(\bm p)}{A(\bm p)}\right).
 \label{eq:qrm-output}
\end{equation}
These formulas allow every input rate to differ.

For equal input errors $p_i=p$, set $z=1-2p$.
The weight distributions above give
\begin{equation}
 A_n(p)=\frac{1+nz^{(n+1)/2}}{n+1},
 \label{eq:qrm-acceptance}
\end{equation}
\begin{equation}
 p_{{\rm out},n}(p)
 =\frac12\left[
 1-\frac{z^n+nz^{(n-1)/2}}{1+nz^{(n+1)/2}}
 \right].
 \label{eq:qrm-homogeneous}
\end{equation}
There are $n(n-1)/6$ logical triples. Hence
\begin{equation}
 A_n(p)=1-np+O(p^2),
 \qquad
 p_{{\rm out},n}(p)=\frac{n(n-1)}6p^3+O(p^4).
 \label{eq:qrm-cubic}
\end{equation}
The cubic coefficients for $n=15,31,63,127$ are
$35,155,651,2667$.

There is one nonzero fixed point $p_{\rm th}$ in $(0,1/2)$.
To see this, write $h=(n+1)/2$ and $x=1-2p$.
The fixed-point equation, after removing its endpoint factors, is
\begin{equation}
 \sum_{j=0}^{h-2}x^{2j-(h-2)}=n.
 \label{eq:qrm-homogeneous-threshold}
\end{equation}
Pairing reciprocal powers shows that its left side decreases
strictly as $x$ increases from zero to one.
Its endpoint values are $+\infty$ and $h-1<n$.
Thus $p_{{\rm out},n}(p)<p$ precisely for
$0<p<p_{\rm th}$ within this interval.

\subsection{Guarantees throughout the input-error box}
\label{sec:qrm-box}

Proposition~\ref{prop:phase-monotonicity} applies directly to the binary
accepted-error space $\ker H_m$. Consequently, the maximum output error on
$[0,\varepsilon]^S\times[0,q]^U$, across $q\le1/2$, is attained at
the upper corner $p_S=\varepsilon\bm1$, $p_U=q\bm1$. Certifying an output error
budget throughout the entire heterogeneous box therefore reduces to evaluating a
two-parameter corner point.

\subsection{Beating the best input with the 15-to-1 protocol}
\label{sec:sharp15}

Fix the smallest error at $s$ and impose $p_i\le q\le1/2$.
By Proposition~\ref{prop:phase-monotonicity} the largest output error
occurs with one error $s$ and all others $q$. The location of this site
does not matter because invertible binary changes of basis act
transitively on the nonzero columns. This assignment also minimizes
acceptance by Eq.~\eqref{eq:qrm-transforms}. Of the 15 nonzero
linear functions, eight assume the value one at the special site and
seven assume the value zero. Thus for $x=1-2s$ and $y=1-2q$,
\begin{equation}
 16A=1+7y^8+8xy^7,\qquad
 16K=xy^{14}+7xy^6+8y^7 .
 \label{eq:one-best}
\end{equation}
Beating or matching the best input is equivalent to $K\ge xA$.
At $0<s<p_{\rm th}$ the inequality is strict at $q=s$ and fails
at $q=1/2$. Monotonicity and analyticity exclude an interval of
equality, yielding the sharp ceilings
\begin{equation}
\begin{array}{cccc}
s&q_{\max}\ \text{at fixed minimum}&q_{\max}/s&A\ \text{at the crossing}\\ \hline
10^{-3}&0.03177036&31.7704&0.636409\\
10^{-4}&0.01504322&150.4322&0.808802
\end{array}
\end{equation}
with rounded decimals. These guarantees condition on a specified
minimum $s$, distinct from the uniform spread promise in
App.~\ref{sec:spread}. By counting triples or expanding
Eq.~\eqref{eq:one-best}, the leading error at $s\le q$ is
$28q^3+7sq^2+O(q^4)$. Setting $s=q^4$ produces the opening example of the Letter, while
$s=\delta/r$ and $q=\delta$ give the leading ratio
$(28r+7)\delta^2$.

An exact spread guarantee holds for this $15$-to-$1$ code across
the entire regime $0<\delta\le1/7$. Writing $F(s,q)$ for the conditional
error determined by Eq.~\eqref{eq:one-best} yields
\begin{equation}
 \sup_{\substack{p_{\max}\le\delta\\p_{\max}\le r p_{\min}}}
 \frac{p_{\rm out}}{p_{\min}}
 =\frac{F(\delta/r,\delta)}{\delta/r},\qquad
 \inf A=\frac{1+15(1-2\delta)^8}{16}.
 \label{eq:rm-sharp}
\end{equation}
Both extrema range over positive rates with the same constraints.
The two extremizing batches can differ.

First, for fixed $q$, $F$ is a nondecreasing ratio of affine
functions of $s$ with decreasing positive denominator. Thus it is
convex in $s$ and $s F_s-F$ is nondecreasing. It is negative even
at $s=q$. Indeed, writing $f(q)=F(q,q)$, transitivity gives
$F_s(q,q)=f'(q)/15$. Substitution into Eq.~\eqref{eq:qrm-homogeneous}
gives
\begin{equation}
 15 f(q)-q f'(q)=\frac{15(1-y)^3}{2(1+15y^8)^2}P(y),
\end{equation}
where the coefficients of $P$ in ascending powers are
\begin{equation}
 (1,3,6,10,15,21,21,7,9,27,61,111,177,259,371,273,190,122,69,31,8).
\end{equation}
Hence $F(s,q)/s$ decreases with $s$ on $(0,q]$. At fixed maximum
$q$, monotonicity on the other sites gives the worst ratio at $s=q/r$.

Next increase $q$ with $s=q/r$. Each harmful pattern of weight
$w\ge3$ has probability $P_w$ with
$q\,d\log P_w/dq\ge w-(15-w)q/(1-q)\ge1$ for $q\le1/7$.
Thus $N/q$ is nondecreasing and $A$ is nonincreasing.
This proves the error assertion. The smallest acceptance occurs
when all rates equal $\delta$ by Eq.~\eqref{eq:qrm-transforms}.

The homogeneous threshold here is $p_{\rm th}\simeq0.14148<1/7$.
For $0<\delta<p_{\rm th}$, put $y=1-2\delta$ and
$B=1+7y^8-y^{14}-7y^6$. The condition $p_{\rm out}\le p_{\min}$
holds for every promised batch exactly when
\begin{equation}
 r\le r_{\rm crit}(\delta)=\frac{2\delta}{1-x_*},\qquad
 x_*=\frac{\sqrt{B^2+256y^{14}}-B}{16y^7}.
 \label{eq:rm-critical}
\end{equation}
Indeed $K=xA$ reduces to $8y^7x^2+Bx-8y^7=0$.
For ceilings $0.01$, $0.02$, and $0.03$ the critical spreads are
approximately $346.157$, $83.671$, and $35.868$, respectively.
For $\delta=0.01$ the minimum acceptance is approximately $0.860090$.
The asymptotic law is $r_{\rm crit}(\delta)\sim1/(28\delta^2)$,
as follows by substituting $s=F(s,\delta)$ in the expansion above.

\paragraph*{Optimality within one round of triorthogonal distillation.}
Consider fifteen independent twirled inputs. Allow a binary
triorthogonal matrix with one odd row $g$ and even rows $H$
\cite{BravyiHaah2012}. The protocol accepts precisely when $He=0$
and then has a logical error precisely when $ge=1$. Allow arbitrary
input permutations and mixtures of these protocols. Unused inputs
correspond to zero columns. For $0<\delta\le0.01$ and every finite
$r\ge1$, the $15$-to-$1$ Reed--Muller protocol minimizes the worst-case
ratio in this class. The conclusion persists with any acceptance
floor up to its minimum in Eq.~\eqref{eq:rm-sharp}.
The comparison rests on a short-code uniqueness property derived from the
Reed--Muller description of triorthogonality~\cite{NezamiHaah2022}.

Suppose no single or double flip is harmful. Append the column
$u=(1,0,\ldots,0)^{\mathsf T}$ to the matrix with rows $g,H$.
This column was absent, since it would make a single flip harmful.
Cancel equal columns in pairs, leaving a nonempty set $V$ containing
$u$. All monomials of degree at most three sum to zero modulo two
on $V$. The constant uses the even length $16$, linear terms use
the now even row weights, and quadratic and cubic terms use the
even overlaps of pairs and triples of distinct rows. Repeated
variables reduce to first powers over the binary field.

A nonempty binary point set on which every monomial of degree at
most $b$ sums to zero modulo two has at least $2^{b+1}$ points.
For $b=0$ the size is even. Otherwise split by any nonconstant
linear functional on the set. Multiplication by either half's
indicator shows that each half satisfies the degree-$(b-1)$
condition. Induction proves the bound. At equality every linear
functional is constant or balanced. On the affine span all
nonconstant characters therefore have mean zero, so Fourier
inversion gives the uniform measure on that span.

It follows that $V$ is an affine four-dimensional subspace of size
$16$, with no cancellations. Projection onto the check coordinates
is injective there. Otherwise $V$ is invariant under addition of
$u$, and a pair other than $\{0,u\}$ survives puncturing with equal
checks and opposite logical bits, giving a harmful double flip.
The projected space contains zero and hence is a linear four-space.
The logical bit is affine on it, with value one at zero. Subtracting
a linear combination of checks makes it constant one. Puncturing
at $u$ thus gives exactly the fifteen nonzero check columns and
the parity rule of the Reed--Muller protocol.

It remains to compare matrices that admit a harmful pattern of
weight one or two. Average the position of the input at $\delta/r$
in Eq.~\eqref{eq:corner}. A given harmful pattern avoids that site
with probability at least $13/15$. Its contribution alone gives
\begin{equation}
 p_{\rm out}\ \ge\ N\ \ge\ (13/15)\,\delta^2(1-\delta)^{13}
 >0.75\,\delta^2 .
\end{equation}
Here the probability of an exact pattern on $w=1,2$ sites is at
least $\delta^w(1-\delta)^{15-w}$ when it avoids the cleanest input.
For Reed--Muller, a harmful pattern is one of 35 triples or has
weight at least five. A union bound and no-fault acceptance give
\begin{equation}
 p_{\rm out}\le
 \frac{35\delta^3+\binom{15}{5}\delta^5}{(1-\delta)^{15}}
 <0.42\,\delta^2 .
\end{equation}
The numerical inequalities follow at $\delta=0.01$ by monotonicity
of the coefficients after division by $\delta^2$. The Reed--Muller
protocol's worst ratio occurs at this extreme batch. At that batch
any symmetrized mixture has an acceptance-weighted mean of its
components' conditional errors. Symmetrizing cannot worsen a
uniform guarantee, so the comparison covers arbitrary input order.
This optimality statement is restricted to the specified one-round
protocols. It leaves the full stabilizer optimization open.

\subsection{Hyperplane placement and its exact tolerance}
\label{sec:qrm-hyper}

Choose a nonzero linear functional $\ell$ on $\F_2^m$ and set
\begin{equation}
 S=\{v\ne0:\ell(v)=0\},
 \qquad
 U=\{v:\ell(v)=1\}.
 \label{eq:qrm-hyperplane}
\end{equation}
There are $(n-1)/2$ clean coordinates and $(n+1)/2$ noisy ones.
A sum of an odd number of columns from $U$ cannot vanish,
so every logical error contains a clean coordinate.

Let $a=(n+1)/4$, $x=1-2\varepsilon$, and $y=1-2q$.
The restrictions of the linear functions to the two sets give
\begin{equation}
 \begin{aligned}
 A_n(\varepsilon,q)
 &=\frac{1+y^{2a}+(4a-2)x^ay^a}{4a},\\
 K_n(\varepsilon,q)
 &=\frac{x^{2a-1}(1+y^{2a})+(4a-2)x^{a-1}y^a}{4a}.
 \end{aligned}
 \label{eq:qrm-hyperplane-exact}
\end{equation}
Together with Eq.~\eqref{eq:qrm-output}, these are exact
finite-error formulas.

Define
\begin{equation}
 B_a(x)=\sum_{j=0}^{a-2}x^{2j},
 \qquad
 Z_a(\varepsilon)=\frac{(2a-1)x^{a-2}}{B_a(x)}.
 \label{eq:qrm-Z}
\end{equation}
The budget test factors as
\begin{equation}
 N-\varepsilon A=\frac{x(1-x^2)}{8a}
 \left[B_a(x)(1+y^{2a})
       -(4a-2)x^{a-2}y^a\right].
 \label{eq:qrm-budget-factor}
\end{equation}
For $0<\varepsilon\leq p_{\rm th}$, the exact full-box tolerance is
\begin{equation}
 q_{\max}(\varepsilon;S)=\frac12\left[
 1-\left(Z_a(\varepsilon)-\sqrt{Z_a(\varepsilon)^2-1}\right)^{1/a}
 \right].
 \label{eq:qrm-qmax}
\end{equation}
Indeed, setting $t=y^a$ reduces the crossing to
$t^2-2Z_a(\varepsilon)t+1=0$.
The relevant root lies in $(0,1)$.
The budget test holds at $q=\varepsilon$ and fails at $q=1/2$.
Its root between them is unique.
Coordinate monotonicity proves the guarantee throughout the box.
Any larger box contains a violating point already below $1/2$,
so the expression also gives the tolerance when the definition
permits $q$ up to one.

For fixed noisy error $q$, put $t=(1-2q)^a$.
Expanding only the clean error gives
\begin{equation}
 p_{{\rm out},n}(\varepsilon,q)
 =\frac{(2a-1)(1-t)^2}{1+t^2+(4a-2)t}\,\varepsilon+O(\varepsilon^2).
 \label{eq:qrm-fixed-noisy}
\end{equation}
The positive-$\varepsilon$ limiting tolerance is
\begin{equation}
 \begin{aligned}
 q_\infty(n)
 &=\frac12\left[1-
       \left(Z_0-\sqrt{Z_0^2-1}\right)^{4/(n+1)}\right],\\
 Z_0&=\frac{2(n-1)}{n-3}.
 \end{aligned}
 \label{eq:qrm-q-limit}
\end{equation}
Because $Z_a'(0)=0$,
$q_{\max}(\varepsilon;S)=q_\infty(n)+O(\varepsilon^2)$ for each fixed block.
As $n$ grows,
\begin{equation}
 q_\infty(n)=\frac{2\log(2+\sqrt3)}n+O(n^{-2}).
 \label{eq:qrm-large-n}
\end{equation}
Thus removing the fixed-noisy-rate error floor requires roughly
half the inputs to improve, but the noise tolerance of this
placement decreases with block size.

\subsection{Sharp clean-input requirements}
\label{sec:qrm-counts}

For an arbitrary clean set $S$, let
\begin{equation}
 \nu(S)=\min_{e\in\mathcal E_{\rm log}}
                       |\supp(e)\cap S|.
\end{equation}
At fixed noisy rates in $(0,1)$,
$p_{\rm out}=\Theta(\varepsilon^{\nu(S)})$ when the clean rates are
positive multiples of $\varepsilon$.
The first nonzero term of the logical-error numerator proves this
statement. Acceptance has a positive constant term.
The same exponent describes the worst output over
$[0,\varepsilon]^S\times[0,q]^U$ for every fixed $0<q<1$.

A noisy set contains no logical support if and only if
$g_U\in\operatorname{rowspan}H_{m,U}$.
For this code, that condition says $U$ is contained in a set
$\{v:\ell(v)=1\}$.
Its largest size is $2^{m-1}$, so the minimum clean count for
$\nu(S)\geq1$ is $2^{m-1}-1$.
Every optimal set is a hyperplane of the form
\eqref{eq:qrm-hyperplane}; there are $n$ such sets.

If $U$ contains two distinct points $u,v$, the logical triple
$\{u,v,u+v\}$ contains at most one clean coordinate.
Thus quadratic suppression requires at least $n-1$ clean inputs.
One noisy input attains it, with
\begin{equation}
 p_{{\rm out},n}(\varepsilon,q)
 =\frac{n-1}{2}\frac{q}{1-q}\,\varepsilon^2+O(\varepsilon^3).
 \label{eq:qrm-one-noisy}
\end{equation}
Every point lies in a logical triple, so cubic suppression
requires all $n$ inputs to improve.
The sharp minimum clean counts for linear, quadratic, and cubic
suppression are therefore
\begin{equation}
 2^{m-1}-1,\qquad 2^m-2,\qquad 2^m-1,
 \label{eq:qrm-clean-counts}
\end{equation}
with $n$, $n$, and one minimum placements, respectively.

\begin{table}[htbp]
\centering
\setlength{\tabcolsep}{6pt}
\renewcommand{\arraystretch}{1.15}
\begin{tabular}{rrrrr}
\toprule
$n$ & Minimum clean counts & Cubic coefficient
    & $p_{\rm th}$ & $q_\infty$\\
\midrule
15  & $7,14,15$    & 35   & 0.14148029 & 0.15558097\\
31  & $15,30,31$   & 155  & 0.06939267 & 0.08004935\\
63  & $31,62,63$   & 651  & 0.03435798 & 0.04058941\\
127 & $63,126,127$ & 2667 & 0.01709455 & 0.02043602\\
\bottomrule
\end{tabular}
\caption{The qubit family under independent phase noise.
The clean counts correspond to output orders $\varepsilon$, $\varepsilon^2$, and $\varepsilon^3$
with fixed noisy-input error. The cubic coefficient is for equal
input errors. The last two columns compare the homogeneous fixed
point with the limiting tolerance of hyperplane placement.}
\label{tab:qrm-family}
\end{table}

\begin{table}[htbp]
\centering
\setlength{\tabcolsep}{6pt}
\renewcommand{\arraystretch}{1.15}
\begin{tabular}{rrrr}
\toprule
$n$ & $q_{\max}$ at $\varepsilon=10^{-3}$
    & $p_{\rm out}$ at $q=0.02$ & Acceptance at $q=0.02$\\
\midrule
15  & 0.15558046 & $1.16901\times10^{-5}$ & 0.844837\\
31  & 0.08004745 & $5.03542\times10^{-5}$ & 0.713070\\
63  & 0.04058450 & $2.12973\times10^{-4}$ & 0.508104\\
127 & 0.02042498 & $9.52984\times10^{-4}$ & 0.258430\\
\bottomrule
\end{tabular}
\caption{Finite-error comparison for hyperplane placement.
Clean input errors are $\varepsilon=10^{-3}$.
Each output error in the third column is also the worst output
over the corresponding uncertainty box.
All four blocks improve on the clean error budget in this example.
The larger blocks give less improvement and lower acceptance.}
\label{tab:qrm-finite-example}
\end{table}

\section{The 15-input qutrit protocol}
\label{app:codes}

In dimension three, the $[[15,1,3]]_3$ triorthogonal code enables cubic-phase
gate-state distillation whose clean-input suppression orders depend on the
combinatorial graph geometry of the input coordinates. Throughout this appendix,
$p_i$ denotes the infidelity of independent input $i$, $A$ denotes the
acceptance probability under ideal stabilizer operations, and $N$ denotes the
accepted-error probability ($p_{\rm out} = N/A$). After fixing the gate-injection
normalization below, Sec.~\ref{sec:qutrit-15} specifies the $[[15,1,3]]_3$ check
matrix and its $25$ weight-three logical supports, and
Sec.~\ref{app:qutrit-placement} proves that orders one, two, and three require
at least $7$, $13$, and $15$ suitably placed accurate inputs.

Prepare the encoded state
$\ket{+_L}=d^{-1/2}\sum_{a=0}^{d-1}\ket{a_L}$.
Use one resource state to inject a diagonal gate $D$ on each physical
qudit. Keep every injection outcome. Only the subsequent code checks
determine whether to accept and decode the block.
For one physical qudit put $\ket{+}=d^{-1/2}\sum_x\ket{x}$. Write
$D\ket{x}=D_x\ket{x}$ and use the resource $Z^eD\ket{+}$, where
$Z\ket{x}=\exp(2\pi i x/d)\ket{x}$. Subtract the data value $x$ from
the resource register modulo $d$, then measure that register.
Outcome $m$ multiplies the amplitude of $\ket{x}$ by
$d^{-1/2}D_{x+m}\exp[2\pi i e(x+m)/d]$.
Apply the diagonal correction with entries $D_x/D_{x+m}$.
The remaining operation is $Z^eD$, up to a global phase. For the cubic-phase gates used here, the correction is Clifford. Every outcome has
probability $1/d$. Acceptance therefore depends only on the code check.
Projecting the resource states directly onto the code would give a
different success probability.

\subsection{Qutrit 15-to-1 distillation}
\label{sec:qutrit-15}

Codes with transversal non-Clifford gates support distillation in odd prime
dimensions~\cite{CampbellAnwarBrowne2012}. This qutrit protocol uses the
$[[15,1,3]]_3$ triorthogonal code~\cite{PrakashRamyaStandardModel2026} in the
coordinate ordering of its doubling construction~\cite{PrakashRamya2026}.
Let $\zeta=e^{2\pi i/9}$, $D=\diag(1,\zeta,\zeta^{-1})$,
$\ket\psi=D\ket{+}$, and $\Pi=\ketbra{\psi}{\psi}$.
The three vectors $Z^a\ket\psi$ form an orthonormal basis, and each noisy input
takes the symmetric phase-error form
\begin{equation}
 \rho_i=(1-p_i)\Pi+\frac{p_i}{2}
   (Z\Pi Z^\dagger+Z^2\Pi Z^{-2}),
\end{equation}
so $p_i$ is the total probability of the two nonzero phase errors.
For $x\in\F_3$, the phase of $D_x$ equals $\zeta^{x^3}$ for any
integer representative of $x$. The injection correction is Clifford since
$x^3-(x+m)^3=-3mx^2-3m^2x-m^3$.

The displayed matrix defines every coordinate label used in the
placement calculations. Its first row is $g$. The remaining four
rows form the check matrix $H_0$.
\begin{equation}
\setlength{\arraycolsep}{3.5pt}
H_{15}=\begin{pmatrix}g\\H_0\end{pmatrix}
=\left(\begin{array}{rrrrrrrrrrrrrrr}
1&1&2&1&2&2&1&2&2&1&2&1&1&2&1\\ \hline
0&0&0&2&1&1&2&0&0&0&1&2&2&1&0\\
0&2&1&2&1&2&1&0&1&2&1&2&1&2&0\\
2&0&1&2&2&1&1&1&0&2&1&1&2&2&0\\
0&0&0&0&0&0&0&2&2&1&2&1&1&2&1
\end{array}\right).
\label{eq:app-H15}
\end{equation}
Let $C_3$ be the row space of $H_0$ over $\F_3$. The state
$\ket{a_L}$ has uniform amplitudes on $ag+C_3$.
Take any three rows of $H_{15}$ and sum their coordinatewise products.
The sum is zero modulo three, except for $(g,g,g)$, where it equals one.
For the transversal gate, the phases must agree modulo nine.
Direct evaluation for all $3\cdot81$ pairs $a\in\F_3$, $v\in C_3$ gives
\begin{equation}
 \sum_{j=1}^{15} \big(\widetilde{(ag+v)_j}\big)^3
 \equiv \widetilde a^{\,3}\pmod 9 ,
\end{equation}
where the tilde selects the representative in $\{0,1,-1\}$.
Consequently, $D^{\otimes15}$ implements logical $D$.
The minimum weight in $\ker H_0\setminus\ker H_{15}$ is $3$,
which gives the $Z$ distance. The minimum weight in
$\bigcup_{a\ne0}(ag+C_3)$ is $7$, which gives the $X$ distance.

Write the local probabilities as $\pi_i(0)=1-p_i$ and
$\pi_i(1)=\pi_i(2)=p_i/2$, and set $w_3(e)=\prod_i\pi_i(e_i)$.
An accepted pattern obeys $H_0e=0$ and multiplies $\ket{a_L}$ by
$\exp(2\pi i a g\cdot e/3)$. Therefore
\begin{equation}
 A_3=\sum_{e\in\ker H_0}w_3(e),\qquad
 N_3=\sum_{\substack{e\in\ker H_0\\g\cdot e\ne0}}w_3(e),\qquad
 p_{\rm out}^{(3)}=N_3/A_3 .
\end{equation}
The acceptance sum spans $177{,}147$ patterns, of which $118{,}098$ produce a
logical error; the $50$ lowest-weight erroneous patterns have weight three and
form pairs $\pm e$ across $25$ supports:
\begin{equation}\label{eq:qutrit-triple-list}
\begin{aligned}
&\{1,2,3\},\ \{1,4,5\},\ \{1,6,7\},\ \{1,8,15\},\ \{1,9,10\},\ \{1,11,12\},\ \{1,13,14\},\ \{2,4,6\},\ \{2,5,7\},\\
&\{2,8,10\},\ \{2,9,15\},\ \{2,11,13\},\ \{2,12,14\},\ \{3,4,7\},\ \{3,10,15\},\ \{3,11,14\},\ \{4,8,12\},\ \{4,9,13\},\\
&\{4,10,14\},\ \{4,11,15\},\ \{5,9,14\},\ \{5,12,15\},\ \{6,8,14\},\ \{6,13,15\},\ \{7,14,15\}.
\end{aligned}
\end{equation}
To leading order at small rates, the two patterns on each support contribute
$2(1/2)^3=1/4$ times the product of its three error rates.
Seven supports contain site $1$ and eighteen avoid it. Hence
\begin{equation}
 p_{\rm out}^{(3)}(\varepsilon,q,\ldots,q)=\tfrac74\varepsilon q^2+\tfrac92q^3+O((\varepsilon+q)^4).
\end{equation}
\subsection{Optimal clean placements for the fifteen-qutrit block}
\label{app:qutrit-placement}

The five-plus-ten coordinate geometry of Eq.~\eqref{eq:app-H15} determines its
minimum accurate-input counts. Its $S_5$ symmetry is an intrinsic property of
the code~\cite{PrakashRamyaStandardModel2026}, expressed here in the coordinate
ordering of Ref.~\cite{PrakashRamya2026}.
Write $v_a,v_b,v_c,v_d,v_e$ for the columns of $H_0$ at coordinates
$1,2,4,14,15$. They obey
\begin{equation}
 \sum_{j\in\{a,b,c,d,e\}}v_j=0,
 \qquad w_{jk}=-v_j-v_k,
 \label{eq:qutrit-five-geometry}
\end{equation}
where any four vertex columns are independent. The ten edge columns
$w_{jk}$ have labels
\begin{equation}
\begin{array}{c|rrrrrrrrrr}
 jk&ab&ac&ad&ae&bc&bd&be&cd&ce&de\\ \hline
 \text{coordinate}&3&5&13&8&6&12&9&10&11&7
\end{array}
\end{equation}
Adding $(2,1,1,2)H_0$ to $g$ gives a logical row
$\widetilde g$ that is zero on the five vertices and one on the ten
edges. This does not change $g\cdot e$ when $H_0e=0$.

By the list in Eq.~\eqref{eq:qutrit-triple-list}, the logical triples take the forms
\begin{equation}
 \{v_a,v_b,w_{ab}\},\qquad
 \{v_a,w_{bc},w_{de}\},
 \label{eq:qutrit-triple-types}
\end{equation}
with all indices distinct in the second expression.
Their column relations are $v_a+v_b+w_{ab}=0$ and
$v_a-w_{bc}-w_{de}=0$.
There are ten triples of the first form and fifteen of the second.
Each supports two logical words, related by an overall sign.

\begin{proposition}[Sharp clean-input requirements]
\label{prop:qutrit-clean-counts}
For the fifteen-qutrit block, the minimum clean counts for
$\nu(S)\geq1,2,3$ are $7,13,15$, respectively.
There are ten, thirty, and one optimal placements at those counts.
A minimum seven-clean placement consists of three vertex coordinates,
the three edges joining them, and the edge joining the other two
vertices. A minimum thirteen-clean placement leaves two adjacent
edge coordinates noisy.
\end{proposition}

\begin{proof}
By Eq.~\eqref{eq:general-support}, $\nu(S)>0$ exactly when $S$
contains the support of a word in $\widetilde g+C_3$.
Such a word has vertex entries $t_j$ and edge entries
$1-t_j-t_k$, with $\sum_jt_j=0$.
If $n_b$ is the number of vertices with $t_j=b$, then
\begin{equation}
 n_0+n_1+n_2=5,
 \qquad n_1+2n_2=0\pmod3.
\end{equation}
Zeros occur at vertices labelled zero, edges joining labels zero
and one, and edges joining two labels equal to two. The resulting count is
\begin{equation}
 n_0+n_0n_1+\binom{n_2}{2}\leq8.
 \label{eq:qutrit-coset-zeros}
\end{equation}
Equality occurs only for $(n_0,n_1,n_2)=(2,3,0)$.
The minimum support therefore has seven coordinates.
Choosing the three vertices with $t_j=1$ gives exactly the
$\binom53=10$ placements stated in the proposition.

For quadratic suppression, no logical triple may contain two noisy
coordinates. Every pair involving a vertex lies in a triple of
Eq.~\eqref{eq:qutrit-triple-types}, as does every pair of disjoint
edges. Two adjacent edges lie in no logical triple. Leaving precisely
such a pair noisy therefore gives $\nu(S)=2$.
There are $5\binom42=30$ adjacent edge pairs.

It remains to exclude every noisy set of size at least three.
Choose any three of its coordinates. If a pair belongs to a logical
triple, that triple contains at most one clean coordinate.
Otherwise the three coordinates are pairwise-intersecting edges.
Three such edges form a star or a triangle.
A three-edge star is contained in the logical support of the
four-edge relation
\begin{equation}
 \sum_{b\ne a}w_{ab}=0.
 \label{eq:qutrit-star-relation}
\end{equation}
A triangle is contained in the logical support of
\begin{equation}
 w_{ab}+w_{ac}+w_{bc}-w_{de}=0.
 \label{eq:qutrit-triangle-relation}
\end{equation}
The sums of their edge coefficients are $1$ and $2$ modulo three,
so both relations are logical. Each contains the chosen three noisy
coordinates and at most one clean coordinate. Thus every set of
three or more noisy coordinates has $\nu(S)\leq1$.

Finally, every coordinate occurs in a logical triple.
Any nonempty noisy set therefore gives $\nu(S)\leq2$.
All fifteen coordinates clean attain $\nu(S)=3$.
\end{proof}

\paragraph{Seven clean inputs.}
Take the three vertices to be $a,b,c$.
In the displayed coordinate convention this gives
$S=\{1,2,3,4,5,6,7\}$ and $U=\{8,\ldots,15\}$.
All ten optimal placements have the same error and acceptance
functions by the $S_5$ symmetry.
Put $x=1-3\varepsilon/2$ and $y=1-3q/2$.
The character sums over $C_3$ and $\widetilde g+C_3$ give
\begin{equation}
 \begin{aligned}
 81A(x,y)&=1+2y^8
  +x^4(18y^4+12y^6+6y^8)\\
  &\quad+x^5(12y^5+6y^6)
  +x^6(6y^4+4y^5+14y^6),
 \end{aligned}
 \label{eq:qutrit-seven-acceptance}
\end{equation}
\begin{equation}
 \begin{aligned}
 81K(x,y)&=x^3(9y^4+6y^6+3y^8)
  +x^4(10y^5+5y^6)\\
  &\quad+x^5(9y^4+6y^5+21y^6)
  +x^7(1+6y^4+5y^8).
 \end{aligned}
 \label{eq:qutrit-seven-character}
\end{equation}
Here $K$ is the accepted phase average, including the acceptance
weight. The two nonzero logical shifts are equally probable, so
$K=(A-N)-N/2$, $N=2(A-K)/3$ and $p_{\rm out}=N/A$.
For homogeneous inputs, set $x=y=1-3p/2$. The formulas reduce to
\begin{equation}
 \begin{aligned}
 81A_{\rm hom}(x)&=1+20x^8+30x^{10}+10x^{11}+20x^{12},\\
 81K_{\rm hom}(x)&=10x^7+25x^9+11x^{10}+30x^{11}+5x^{15}.
 \end{aligned}
 \label{eq:qutrit-homogeneous}
\end{equation}
Thus $p_{\rm out}=25p^3/4+O(p^4)$.
The unique nonzero fixed point below $2/3$ is
$p_*\simeq0.229751775925$.
The fixed-point numerator factors as
\begin{equation}
 81(xA_{\rm hom}-K_{\rm hom})
 =x(1-x^3)(5x^{11}-20x^9-5x^8-9x^6+x^3+1).
\end{equation}
A Sturm count gives exactly one root of the last factor in $(0,1)$.

At $\varepsilon=0$ the acceptance is $A_0(q)$. Expanding the error numerator gives
\begin{equation}
 \begin{aligned}
 A_0(q)&=\frac{8y^8+32y^6+16y^5+24y^4+1}{81},\\
 N(\varepsilon,q)&=\varepsilon N_1(q)+O(\varepsilon^2),\\
 N_1(q)&=\frac{(y-1)^2}{81}
 \left(20y^6+40y^5+41y^4+28y^3+21y^2+14y+7\right).
 \end{aligned}
 \label{eq:qutrit-seven-leading}
\end{equation}
Therefore
\begin{equation}
 p_{\rm out}(\varepsilon,q)
 =\frac{N_1(q)}{A_0(q)}\,\varepsilon+O(\varepsilon^2).
 \label{eq:qutrit-seven-linear}
\end{equation}
In particular, the output has no error floor at fixed noisy rate.

The limiting tolerance is determined by $N_1=A_0$.
Their difference is
\begin{equation}
 N_1-A_0=\frac{4y^8-17y^6-10y^5-6y^4+2}{27}.
\end{equation}
Its numerator decreases strictly with $y\in(0,1)$ and has opposite
signs at the endpoints. The corresponding unique root in
$q\in(0,2/3)$ satisfies
\begin{equation}
 243q^8-1296q^7+2565q^6-2016q^5-372q^4
 +1920q^3-1488q^2+512q-64=0.
 \label{eq:qutrit-seven-limit-polynomial}
\end{equation}
It is bracketed by
\begin{equation}
 0.2772345479792633<q_\infty<0.2772345479792634.
 \label{eq:qutrit-seven-limit}
\end{equation}
For small positive $\varepsilon$,
$q_{\max}(\varepsilon;S)=q_\infty+O(\varepsilon)$.

At $\varepsilon=10^{-3}$, set $x=1997/2000$ in
Eqs.~\eqref{eq:qutrit-seven-acceptance} and
\eqref{eq:qutrit-seven-character}.
The budget equation is $xA(x,y)-K(x,y)=0$.
Its unique crossing in $q\in(10^{-3},2/3)$ obeys
\begin{equation}
 0.2771316469222289
 <q_{\max}(10^{-3};S)
 <0.2771316469222290.
 \label{eq:qutrit-seven-finite-tolerance}
\end{equation}
Acceptance at the crossing is approximately $0.0769354$.
Proposition~\ref{prop:phase-monotonicity} places the worst output
at the upper corner of the uncertainty box throughout this range.
Thus both limiting and finite-error tolerances apply when the seven
clean errors are only bounded above by $\varepsilon$.

\paragraph{Thirteen clean inputs.}
Leave the adjacent edges $w_{ab},w_{ac}$, at coordinates $3,5$,
noisy. At $\varepsilon=0$ the acceptance is $(1-q)^2$.
Each noisy edge lies in four logical triples, and no triple contains
both edges. There are therefore sixteen logical words with two clean
faults and one noisy fault.
Using Eq.~\eqref{eq:qutrit-five-geometry}, the weight-four logical
supports containing both noisy edges are
\begin{equation}
 \{w_{ab},w_{ac},w_{ad},w_{ae}\},\quad
 \{w_{ab},w_{ac},w_{bc},w_{de}\},\quad
 \{w_{ab},w_{ac},w_{bc},v_j\}\quad(j=a,b,c).
\end{equation}
Each supports a pair of opposite logical words, giving ten words
with two clean faults and two noisy faults.
Their local probabilities yield
\begin{equation}
 \begin{aligned}
 N(\varepsilon,q)
 &=\left[2q(1-q)+\frac58q^2\right]\varepsilon^2
       +O(\varepsilon^3),\\
 p_{\rm out}(\varepsilon,q)
 &=\left[\frac{2q}{1-q}
        +\frac58\left(\frac{q}{1-q}\right)^2\right]
       \varepsilon^2+O(\varepsilon^3).
 \end{aligned}
 \label{eq:qutrit-thirteen-leading}
\end{equation}
Thus quadratic suppression is possible at every fixed $0<q<1$
with two noisy inputs, provided they occupy adjacent edge coordinates.
The count and placement condition are both sharp.

\section{Distillation in prime dimensions greater than three}
\label{sec:prime-qudit-distillation}

In every prime dimension $d > 3$, Campbell's polynomial evaluation
codes~\cite{Campbell2014}---implemented via syndrome
correction~\cite{CampbellAnwarBrowne2012}---yield permutation-invariant error
and acceptance maps in which only the number of accurate inputs (never their
locations) governs error suppression. Moreover, a collective group product bound
suffices for an exact worst-case guarantee across heterogeneous inputs. Below,
Sec.~\ref{sec:qudit-code} reviews the code, cubic-phase target, and physical
syndrome-corrected acceptance probability; Sec.~\ref{sec:qudit-enum} derives
exact support-count and character-sum enumerators; Sec.~\ref{sec:pooled-rates}
proves the collective geometric-mean guarantee; Sec.~\ref{sec:qudit-clean}
determines the accurate-input counts and noisy-input ceilings;
Sec.~\ref{sec:homogeneous-all-degrees} proves uniqueness of the homogeneous
threshold at every allowed degree; Sec.~\ref{sec:qudit-ex} tabulates
$d \in \{5,7,11,13\}$; and Sec.~\ref{sec:qudit-num} summarizes the exact
rational root certifications.

\subsection{Code, target, and physical success probability}
\label{sec:qudit-code}

Set $n=d-1$ and label the coordinates by $x\in\mathbb F_d^*$.
For an integer $\ell\geq1$ satisfying $3\ell<n$, define
\begin{equation}
 g_x=1,\qquad H_{j,x}=x^j\quad(1\leq j\leq\ell),
 \qquad G=\begin{pmatrix}g\\H\end{pmatrix}.
 \label{eq:qudit-check-matrices}
\end{equation}
Let $L_X$ be the row space of $H$, let $C$ be the row space of $G$,
and let $L_Z=C^\perp$. The CSS code has stabilizers $X[h]$ for
$h\in L_X$ and $Z[z]$ for $z\in L_Z$. It encodes one qudit with basis
\begin{equation}
 |a_L\rangle=d^{-\ell/2}\sum_{h\in L_X}|ag+h\rangle.
 \label{eq:qudit-logical-basis}
\end{equation}
Write $\omega=e^{2\pi i/d}$ and define
\begin{equation}
 U=\sum_{a\in\mathbb F_d}\omega^{a^3}|a\rangle\langle a|,
 \quad |M_d\rangle=U|+\rangle,
 \quad |+\rangle=d^{-1/2}\sum_a|a\rangle.
 \label{eq:qudit-cubic-target}
\end{equation}
For $f(x)=a+\sum_{j=1}^{\ell}h_jx^j$, every nonconstant term of
$f(x)^3$ has degree between one and $3\ell<n$. Finite-field power
sums give
\begin{equation}
 \sum_{x\ne0}f(x)^3=-a^3,\qquad
 U^{\otimes n}|a_L\rangle=\omega^{-a^3}|a_L\rangle.
 \label{eq:qudit-transversality}
\end{equation}
Thus the transversal gate implements logical $U^\dagger$. After
decoding, the Clifford parity $R|a\rangle=|-a\rangle$ converts
$U^\dagger|+\rangle$ to $|M_d\rangle$. The condition $d>3$ is
essential because in dimension three $a^3=a$ and $U$ is a Pauli operator.

The independent input states are
\begin{equation}
 \rho_i=(1-p_i)|M_d\rangle\langle M_d|
 +\frac{p_i}{d-1}\bigl(I-|M_d\rangle\langle M_d|\bigr).
 \label{eq:qudit-input-model}
\end{equation}
Equivalently, the phase-error label $e_i\in\mathbb F_d$ is zero
with probability $1-p_i$, and each nonzero label has probability
$p_i/(d-1)$. The states $Z^{e_i}|M_d\rangle$ form an orthonormal
basis. Equality of the nonzero-label probabilities is an assumption
of this noise model.

The protocol measures every $Z$ check and retains every syndrome.
An outcome-dependent tensor product of powers of $C_U=UXU^\dagger$
corrects the syndrome to zero. This correction is Clifford because
its diagonal phase difference is quadratic. The protocol then
measures the $X$ checks, accepts their zero syndrome, decodes, and
applies $R$. Twirling by $C_U$ can first remove coherences in the
magic-state basis.

Let $\Pi_s$ project onto a $Z$ syndrome. A correction can be chosen
so that $C_U[w]\Pi_s=\Pi_0C_U[w]$. Every product basis state
$Z[e]|M_d\rangle^{\otimes n}$ is an eigenstate of $C_U[w]$.
The resource product has uniform computational probabilities.
Each $Z$ syndrome therefore occurs with probability $d^{-(n-\ell-1)}$,
independent of $e$. After correction, every branch is proportional
to the projection onto the span of $\{\ket{ag+h}:a\in\F_d,h\in L_X\}$.
On a basis word $ag+h$ the cubic phase depends only on $a$, by
Eq.~\eqref{eq:qudit-transversality}. The remaining dependence on $h$
is the factor $\omega^{h\cdot e}$. Averaging this factor over $L_X$
gives one if $He=0$ and zero otherwise. Thus every corrected branch
passes the $X$ checks in the first case and fails them in the second. Summing the $d^{n-\ell-1}$ retained
$Z$ outcomes gives the physical probabilities
\begin{equation}
 \begin{aligned}
 A(\boldsymbol p)&=\Pr(He=0),\\
 B(\boldsymbol p)&=\Pr(Ge=0),\qquad N=A-B.
 \end{aligned}
 \label{eq:qudit-physical-probabilities}
\end{equation}
Indeed, an accepted error has decoded phase label $g\cdot e$ before
the parity sign reversal. Therefore $p_{\rm out}=N/A$, and the
physical acceptance $A$ approaches one as all input errors vanish.

\subsection{Exact heterogeneous enumerators}
\label{sec:qudit-enum}

Every $w$-column submatrix of $H$ has rank $\min(\ell,w)$ because its
columns are nonzero multiples of Vandermonde columns. The corresponding
rank for $G$ is $\min(\ell+1,w)$. On any specified set of $w$
coordinates, inclusion--exclusion gives the numbers of full-support
accepted and harmless errors,
\begin{equation}
 \begin{aligned}
 a_w&=\sum_{j=0}^w(-1)^j\binom wj
             d^{\max(w-j-\ell,0)},\\
 b_w&=\sum_{j=0}^w(-1)^j\binom wj
             d^{\max(w-j-\ell-1,0)}.
 \end{aligned}
 \label{eq:qudit-support-counts}
\end{equation}
In particular, $a_0=b_0=1$, both counts vanish for
$1\leq w\leq\ell$, and $a_{\ell+1}=d-1$, $b_{\ell+1}=0$.
Put
\begin{equation}
 t_i=\frac{p_i}{(d-1)(1-p_i)},\qquad
 E_w(\boldsymbol t)=\sum_{|S|=w}\prod_{i\in S}t_i,
 \qquad E_0=1.
\end{equation}
The complete heterogeneous probabilities are
\begin{equation}
 \begin{aligned}
 A(\boldsymbol p)
 &=\prod_i(1-p_i)\sum_{w=0}^n a_wE_w(\boldsymbol t),\\
 N(\boldsymbol p)
 &=\prod_i(1-p_i)\sum_{w=0}^n(a_w-b_w)E_w(\boldsymbol t).
 \end{aligned}
 \label{eq:qudit-heterogeneous-enumerator}
\end{equation}
They are invariant under every permutation of the input rates.
This follows from the restricted ranks, without requiring every
coordinate permutation to be a code automorphism.

An equivalent character sum avoids enumeration of $\ker H$.
For $\eta_i=1-dp_i/(d-1)$,
\begin{equation}
 \begin{aligned}
 A(\boldsymbol p)
 &=d^{-\ell}\sum_{u\in\mathbb F_d^\ell}
   \prod_{i:(H^{\mathsf T}u)_i\ne0}\eta_i,\\
 B(\boldsymbol p)
 &=d^{-(\ell+1)}\sum_{v\in\mathbb F_d^{\ell+1}}
   \prod_{i:(G^{\mathsf T}v)_i\ne0}\eta_i.
 \end{aligned}
 \label{eq:qudit-character-enumerator}
\end{equation}
The support counts evaluate the same probabilities using only
$n+1$ coefficients. Both forms evaluate the same probability map.
Multiplying every error label by a nonzero field element preserves its
probability and permutes the nonzero logical labels. These labels thus
remain equiprobable after a successful round, so the stated noise
family is closed under iteration.

For $0\leq p_i\leq(d-1)/d$, Proposition~\ref{prop:phase-monotonicity} places the
largest conditional output error at the upper corner of an input
error box. The acceptance is coordinatewise nonincreasing on the
same domain, directly from Eq.~\eqref{eq:qudit-character-enumerator}.
Thus the same corner gives the lowest acceptance and the largest
expected input consumption $n/A$.

\subsection{Guarantees from aggregate input bounds}
\label{sec:pooled-rates}

Suppose calibration constrains a group of inputs collectively.
Keep the independent symmetric noise model in
Eq.~\eqref{eq:qudit-input-model} and assume $0\le p_i\le h=(d-1)/d$.
Set $r_i=p_i/h$ and $\lambda_i=1-r_i$. Then
$\rho_i=\lambda_i\op{M_d}+(1-\lambda_i)I/d$.

One can estimate the product of the $\lambda_i$ within a group $T$
from independent calibration batches with the same rates. This requires
a calibrated measurement in the magic basis, outside the distillation
circuit. Record only the sum of the measured shifts modulo $d$.
For each nonzero Fourier mode, the expectation at site $i$ is
$1-p_i/h=\lambda_i$. Independence and Fourier inversion therefore give
\begin{equation}
 \Pr\!\left(\sum_{i\in T}e_i=0\pmod d\right)
 =\frac{1+(d-1)\prod_{i\in T}\lambda_i}{d}.
\end{equation}
The true probability determines the product. With finitely many batches,
a lower confidence limit on this probability gives a lower limit on
the product. The proposition below takes a positive product bound as given.
Appendix~\ref{sec:acceptance-bounds} instead uses only the distillation
checks themselves.

To generate a label, draw an independent Bernoulli variable $I_i$
with mean $r_i$. If $I_i=0$, set $e_i=0$. Otherwise draw $e_i$
uniformly from the entire field, including zero. The probability of
each nonzero value is $r_i/d=p_i/(d-1)$, as required.
The auxiliary variables are unobserved and require no physical
operation. In particular, $K=\sum_i I_i$ counts uniform draws and
can exceed the number of nonzero errors.

Conditional on $R=\{i:I_i=1\}$, the labels on $R$ are uniform on
$\mathbb F_d^{|R|}$. A linear map of rank $b$ on that space has
zero output with probability $d^{-b}$ by counting its kernel.
Thus, for any check matrix $H$ and logical row $g$, acceptance
and correct acceptance have conditional probabilities
$d^{-\rank H_R}$ and $d^{-\rank G_R}$, respectively,
where $G$ stacks $g$ above $H$.
For the polynomial codes, the restricted ranks give
\begin{equation}
 \begin{aligned}
 A&=\mathbb E\!\left[d^{-\min(K,\ell)}\right],\\
 N&=h\,d^{-\ell}\Pr(K\ge\ell+1).
 \end{aligned}
 \label{eq:pooled-rank}
\end{equation}
The two restricted ranks coincide for $K\le\ell$ and differ by one
otherwise. Increasing any $r_i$ makes $K$ stochastically larger,
as seen by coupling $I_i$ to the same uniform random number at
both rates. Consequently $A$ is nonincreasing and $N$ and
$p_{\rm out}=N/A$ are nondecreasing.

\begin{proposition}
\label{prop:pooled-rates}
Let $T_1, T_2, \ldots, T_b$ be disjoint nonempty groups of inputs of the
polynomial code. Suppose the only constraints within the groups,
besides the stated noise model, are
\begin{equation}
 \prod_{i\in T_j}\lambda_i\ge v_j,\qquad 0<v_j\le1.
\end{equation}
Hold the remaining rates fixed in $[0,h]$.
Both the largest conditional error and the smallest acceptance
are attained simultaneously by setting
\begin{equation}
 p_i=h\left(1-v_j^{1/|T_j|}\right),\qquad i\in T_j .
 \label{eq:pooled-corner}
\end{equation}
This assignment also maximizes the mean input consumption $n/A$
for independent repeated attempts with the same rates.
\end{proposition}

\begin{proof}
All $\lambda_i$ within a constrained group are positive. Write
$x_i=-\log\lambda_i$. The group constraint is
$\sum_{i\in T_j}x_i\le-\log v_j$ with $x_i\ge0$.
Increasing an $x_i$ until the constraint is tight can only
increase $N$ and decrease $A$ in the weak sense.

For two indices $i,k$ in that group, replace $x_i,x_k$ by their
arithmetic mean, leaving every other input unchanged.
The probability that $I_i+I_k=0$ remains $\lambda_i\lambda_k$.
The probability that $I_i+I_k=2$ increases by
\begin{equation}
 (1-\sqrt{\lambda_i\lambda_k})^2
 -(1-\lambda_i)(1-\lambda_k)
 =(\sqrt{\lambda_i}-\sqrt{\lambda_k})^2\ge0 .
\end{equation}
Thus probability moves from one uniform draw to two.
Independence of the remaining indicators implies that the total
$K$ increases in stochastic order. Equation~\eqref{eq:pooled-rank}
gives the desired directions for $N$ and $A$ at every such step.
For a group of size at least two, repeatedly average its largest
and smallest $x_i$. Each step decreases the sum of squared
deviations from the fixed group mean by half the squared range.
That sum is bounded below by zero, so the range tends to zero.
By continuity and $A\ge d^{-\ell}>0$, the equal assignment
attains the stated extrema. Applying this argument to each group
proves the result.
\end{proof}

The stochastic comparison of the uniform-draw counts is a known
ordering of sums of independent Bernoulli variables~\cite{BolandSinghCukic2002}.
The proof above makes explicit how that ordering simultaneously controls both
the numerator and the denominator of the conditional distillation error through
Eq.~\eqref{eq:pooled-rank}. Equalizing the log-parameters within each
constrained group can only lower both the conditional output fidelity
and the acceptance probability, with equality possible.

For example, let $m$ inputs have individual bounds
$p_i\le\varepsilon<h$, and let the remaining $t=n-m>0$
satisfy only $\prod_{i\in U}\lambda_i\ge v>0$ with $p_i\in[0,h]$.
The sharp test for $p_{\rm out}\le\varepsilon$ is to evaluate
$N-\varepsilon A$ with the first $m$ rates equal to
$\varepsilon$ and the last $t$ equal to $q=h(1-v^{1/t})$.
The guarantee holds precisely when the result is nonpositive.
This is the same test as for individual upper bounds $q$ on the
last $t$ inputs, even though the product constraint allows some
of them to exceed $q$ when $t>1$ and $v<1$.
The same extremum holds if the first group also has only a
product bound, $\prod_{i\in S}\lambda_i\ge(1-\varepsilon/h)^m$.

For a concrete example, take $d=11$, $\ell=3$, and seven inputs
of error $10^{-3}$. Give the other three inputs depolarizing parameters
$(13/20,4/5,4563/5000)$. Their product is
$59319/125000=(39/50)^3$, the same as for three inputs of error
$1/5$. The unequal error rates are $(7/22,2/11,437/5500)$.
The first exceeds $1/5$. Exact evaluation of either the support
enumerator or Eq.~\eqref{eq:pooled-rank} gives
\begin{equation}
\begin{array}{c|cc}
\text{Last three input rates} & A & p_{\rm out}\\ \hline
(7/22,2/11,437/5500) & 0.509943530967 & 6.62963974936\times10^{-8}\\
(1/5,1/5,1/5) & 0.508426791902 & 1.13657845905\times10^{-7}
\end{array}
\end{equation}
where the displayed probabilities are rounded. The equal-rate assignment
has both the larger conditional error and the smaller acceptance,
as the aggregate bound predicts.

\subsection{How many inputs must become accurate?}
\label{sec:qudit-clean}

The phase distance is $D=\ell+1$. Every $D$-element coordinate set
supports $(d-1)$ nonzero logical phase errors: its restriction
of $H$ has a one-dimensional kernel, while its restriction of $G$
is invertible, and every nonzero kernel vector has full support. A polynomial of degree at most $\ell$ with nonzero constant
term has at most $\ell$ roots, attained by taking $\ell$ distinct
nonzero roots. Thus the logical $X$ distance is $n-\ell$ and
the CSS distance is $D$ for $3\ell<n$.

Let $S$ contain $m$ inputs with errors equal to positive constants
times $\varepsilon$, and let $t=n-m$ inputs retain fixed errors in $(0,1)$.
The minimum number of errors on $S$ in a nontrivial accepted logical pattern is
\begin{equation}
 \nu(S)=\max\{D-t,0\}.
 \label{eq:qudit-clean-order}
\end{equation}
The distance gives the lower bound. A $D$-element support containing
as many noisy coordinates as possible attains it. Every placement
with $m$ clean inputs therefore has the same suppression order.
The same order describes the worst case when the clean rates are only
bounded above by $\varepsilon$.
The minimum clean count for order at least $k$ is
\begin{equation}
 m_k=n-\ell+k-1,\qquad 1\leq k\leq D.
 \label{eq:qudit-minimum-clean-count}
\end{equation}
For $t\geq D$, logical errors supported entirely on the noisy inputs
produce an error floor.

For $t\leq\ell$, take the clean errors to be $\varepsilon$ and the
noisy errors to be $q\in(0,1)$. With $k=D-t$,
\begin{equation}
 \begin{aligned}
 p_{\rm out}
 &=\binom{m}{k}
   \frac{q^t}{(d-1)^\ell(1-q)^t}\,
   \varepsilon^k+O(\varepsilon^{k+1}),\\
 A&=(1-q)^t+O(\varepsilon).
 \end{aligned}
 \label{eq:qudit-clean-leading-term}
\end{equation}
The leading logical errors use all $t$ noisy coordinates and
$k$ clean coordinates, with $\binom{m}{k}(d-1)$ such assignments; at
$\varepsilon=0$, linear independence of the noisy columns of $H$ makes the zero
error their sole accepted pattern.

For the smallest clean set, $m=n-\ell$ and $t=\ell$, the leading
contraction factor is
\begin{equation}
 \alpha_d(q)=(n-\ell)
 \left[\frac{q}{(d-1)(1-q)}\right]^\ell.
 \label{eq:qudit-linear-contraction}
\end{equation}
The limiting noisy-input ceiling is consequently
\begin{equation}
 q_\infty=
 \frac{d-1}{d-1+(n-\ell)^{1/\ell}},
 \label{eq:qudit-asymptotic-ceiling}
\end{equation}
which lies below $(d-1)/d$. For every fixed $q<q_\infty$,
sufficiently small $\varepsilon$ therefore guarantees
$p_{\rm out}\leq\varepsilon$ throughout the box with
$p_i\leq\varepsilon$ on the clean inputs and $p_i\leq q$ on the
others. For $q>q_\infty$, its upper corner violates the benchmark
when $\varepsilon$ is sufficiently small. Thus the finite error-box
ceiling tends to $q_\infty$ as $\varepsilon\downarrow0$.

\subsection{Homogeneous threshold for every allowed degree}
\label{sec:homogeneous-all-degrees}

For $0<p<h$ set $r=p/h$ and $u=r/(1-r)$. In the homogeneous
case $K$ is binomial with parameters $n,r$.
Equation~\eqref{eq:pooled-rank} gives
\begin{equation}
 \begin{aligned}
 \frac{d^\ell(1+u)^{n+1}}{h u}(N-pA)
 &=
 \frac{1+u}{u}\sum_{k=\ell+1}^n\binom nk u^k
 -\sum_{k=0}^n d^{\ell-\min(k,\ell)}\binom nk u^k\\
 &=\sum_{j=\ell}^{n-1}\binom n{j+1}u^j
 -\sum_{j=0}^{\ell}d^{\ell-j}\binom nj u^j .
 \end{aligned}
 \label{eq:homogeneous-descartes}
\end{equation}
The constant coefficient is negative and the leading coefficient
is positive since $1\le\ell$ and $3\ell<n$. The coefficients
below degree $\ell$ are negative and those above it are positive.
Regardless of the coefficient at degree $\ell$, there is exactly
one sign change after omitting zero coefficients. Descartes' rule
of signs and continuity give a unique positive root.
As $u$ increases from zero to infinity, $p$ increases from zero
to $h$. Hence the unique interior fixed point $p_*$ separates
strict contraction below it from strict expansion above it.
The endpoints zero and $h$ are fixed. The conditional distribution
of nonzero output labels is uniform by field scaling.
With independent blocks and fresh independent attempts, the same
homogeneous map therefore applies at each round.
Its iterates in $(0,p_*)$ decrease to zero, and those in $(p_*,h)$
increase to $h$, by continuity and the absence of other fixed points.

For $t=\ell$, $m=n-\ell$, and $0<\varepsilon\le p_*$, the
upper-corner error at $q=\varepsilon$ is at most $\varepsilon$.
At $q=h$, all $\ell$ noisy coordinates make uniform draws, so
Eq.~\eqref{eq:pooled-rank} gives
\begin{equation}
 A=d^{-\ell},\qquad
 p_{\rm out}=h[1-(1-\varepsilon/h)^m]>\varepsilon
\end{equation}
because $m>1$. The map in $q$ is nondecreasing and analytic on
$[0,h]$ since its denominator is positive. Two crossings would
force a constant interval and hence a constant map, contradicting
the endpoint values. The unique crossing in $[\varepsilon,h)$
is the full-box ceiling, since each larger box contains a
violation at or below $h$. Equivalently, the sharp group
product requirement is $v\ge(1-q_{\max}/h)^\ell$.

\subsection{Examples in dimensions five, seven, eleven, and thirteen}
\label{sec:qudit-ex}

Choose $\ell=\lfloor(d-2)/3\rfloor$. For homogeneous error $p$,
\begin{equation}
 p_{\rm out}=
 \frac{\binom nD}{(d-1)^{D-1}}p^D+O(p^{D+1}).
 \label{eq:qudit-homogeneous-leading-term}
\end{equation}
Table~\ref{tab:qudit-homogeneous} lists four examples. The threshold
$p_*$ is the unique nonzero fixed point below $(d-1)/d$, with
contraction across $0<p<p_*$. The preceding proof establishes uniqueness
at every allowed degree. For the displayed examples, exact Sturm
sequences independently count the roots of the probability polynomials
in Eq.~\eqref{eq:qudit-heterogeneous-enumerator}. Here $p$ denotes infidelity,
not the identity-mixture parameter of a depolarizing channel.

\begin{table}[htbp]
\centering
\setlength{\tabcolsep}{7pt}
\renewcommand{\arraystretch}{1.28}
\begin{tabular}{ccccc}
\toprule
$d$ & $n$ & $D$ & Leading $p_{\rm out}$ & $p_*$ \\
\midrule
5 & 4 & 2 & $\tfrac32p^2$ & $0.363122566$ \\
7 & 6 & 2 & $\tfrac52p^2$ & $0.232259865$ \\
11 & 10 & 4 & $\tfrac{21}{100}p^4$ & $0.531656302$ \\
13 & 12 & 4 & $\tfrac{55}{192}p^4$ & $0.478702583$ \\
\bottomrule
\end{tabular}
\caption{Homogeneous performance of the established prime-qudit
code family. Physical acceptance tends to one as $p\to0$.}
\label{tab:qudit-homogeneous}
\end{table}

At the minimum clean count and $0<\varepsilon\le p_*$, the
finite-$\varepsilon$ ceiling is the unique root in
$[\varepsilon,(d-1)/d)$ of
\begin{equation}
 N(\varepsilon^{\times(n-\ell)},q^{\times\ell})
 -\varepsilon A(\varepsilon^{\times(n-\ell)},q^{\times\ell})=0,
\end{equation}
a polynomial of degree at most $\ell$ in $q$.
Table~\ref{tab:qudit-heterogeneous} gives the ceiling at
$\varepsilon=10^{-3}$ and its limit. Each finite-$\varepsilon$ entry has
exactly one root in $(0,(d-1)/d)$, certified by rational Sturm
sequences.

\begin{table}[htbp]
\centering
\setlength{\tabcolsep}{7pt}
\renewcommand{\arraystretch}{1.18}
\begin{tabular}{cccc}
\toprule
$d$ & Minimum clean inputs & $q_{\max}(10^{-3})$ & $q_\infty$ \\
\midrule
5 & 3 & $0.571122051$ & $4/7$ \\
7 & 5 & $0.544709207$ & $6/11$ \\
11 & 7 & $0.839265463$ & $0.839423971$ \\
13 & 9 & $0.852068015$ & $0.852267653$ \\
\bottomrule
\end{tabular}
\caption{Noisy-input ceilings with the smallest clean set that
removes an error floor. The guarantee is $p_{\rm out}\leq\varepsilon$
for every input in the corresponding error box.}
\label{tab:qudit-heterogeneous}
\end{table}

Acceptance remains part of the cost. At $q=q_\infty$ and
$\varepsilon\to0$, it approaches $(1-q_\infty)^\ell$.
For $d=11$ and $d=13$ these limits are about $0.00414$ and
$0.00322$, respectively. Operation near the maximal noisy-input
ceiling therefore requires many attempts. For any fixed smaller
$q$, Eq.~\eqref{eq:qudit-clean-leading-term} gives the corresponding
nonzero acceptance limit.

\subsection{Numerical evaluation of the probability maps}
\label{sec:qudit-num}

The numerical values in this Supplemental Material are evaluations of
the stated probability maps. For the qubit family, the closed character
sums in Eq.~\eqref{eq:qrm-homogeneous} and
Eq.~\eqref{eq:qrm-hyperplane-exact} determine both error and acceptance.
For the qudit family, Eqs.~\eqref{eq:qudit-heterogeneous-enumerator}
and \eqref{eq:qudit-character-enumerator} give the same quantities
through support counts and finite-field sums, respectively.
At rational input rates the coefficients and budget polynomials
are rational. Root counts are obtained before rounding their
real roots to the displayed decimals.

\section{Bounding the output error from acceptance statistics}
\label{sec:acceptance-bounds}

A block can pass the same fraction of the time under different allocations
of noise, raising the question of how large the conditional output error can
be when only the binary pass probability is observed (in contrast to optimal
recovery under unknown noise~\cite{ChengLi2026} or Pauli-channel estimation
from full syndrome distributions~\cite{Wagner2022,Wagner2023}). Below,
Sec.~\ref{sec:pass-qudit} proves that equal rates attain the worst case for
prime-dimensional polynomial codes, Sec.~\ref{sec:pass-qubit} proves the sharp
logical-triple bound across $0\le a\le1$ for Reed--Muller qubit protocols,
Sec.~\ref{sec:pass-comparison} compares equal-rate fits against worst-case
allocations, and Sec.~\ref{sec:pass-confidence} converts finite-sample pass
counts into confidence limits.

Assume ideal stabilizer operations, independent symmetric phase errors,
and $0\le p_i\le(d-1)/d$. Write $A$ for the pass probability and
$N$ for the probability of passing with a logical error. For an
acceptance floor $0\le a\le1$, define
\begin{equation}
 \mathcal E(a)\coloneqq
 \max_{\substack{0\le p_i\le(d-1)/d\\ A(\boldsymbol p)\ge a}}
       \frac{N(\boldsymbol p)}{A(\boldsymbol p)} .
 \label{eq:pass-supremum}
\end{equation}
Whenever the floor $a$ itself is attainable, both code families
achieve the maximum at $A=a$. Thus the same upper bounds apply
when the exact pass probability is known.

\subsection{Polynomial codes at fixed acceptance}
\label{sec:pass-qudit}

Consider the polynomial evaluation codes of App.~\ref{sec:prime-qudit-distillation},
with prime $d\ge5$, $n=d-1$, and $1\le\ell$ satisfying $3\ell<n$, under the
symmetric phase-noise model of Eq.~\eqref{eq:qudit-input-model} with
$0\le p_i\le h=(d-1)/d$. In Eq.~\eqref{eq:pooled-rank},
$K$ counts uniform field draws made independently with probabilities $r_i=p_i/h$.
At $\ell=1$, Eq.~\eqref{eq:pooled-rank} gives
$A=d^{-1}+h\prod_i(1-r_i)$, so lower-bounding $A$ is equivalent to
lower-bounding the product $\prod_i\lambda_i$ in Proposition~\ref{prop:pooled-rates};
for $\ell>1$, $A$ also depends on $\Pr(K=k)$ across $1 \le k \le \ell-1$, yet
equal rates still attain the worst case.

\begin{proposition}
\label{prop:pass-qudit}
Let $d^{-\ell}\le a\le1$, let $Y$ follow a binomial distribution with $n$ trials
and success probability $r$, and choose $r\in[0,1]$ such that
$\mathbb E[d^{-\min(Y,\ell)}]=a$. At acceptance floor $a$,
\begin{equation}
 \mathcal E(a)=\frac{h\,d^{-\ell}}{a}\Pr(Y>\ell),
 \label{eq:pass-qudit}
\end{equation}
attained by setting $p_i=hr$ for every $i$.
\end{proposition}

\begin{proof}
At equal rates, acceptance decreases continuously and strictly from $1$ to
$d^{-\ell}$ as $r$ increases from $0$ to $1$, because $\Pr(Y=0)$ decreases
strictly and every cumulative tail $\Pr(Y\le j)$ is nonincreasing; this
monotonicity makes $r$ unique. At $a=1$, Eq.~\eqref{eq:pooled-rank} forces
$K=0$ almost surely and yields $\mathcal E(1)=0$. At $a=d^{-\ell}$,
Eq.~\eqref{eq:pooled-rank} gives $p_{\rm out}\le h$, saturated at $r=1$.

Across $0<r<1$, write $f_k=\Pr(K=k)$ and $b_k=\Pr(Y=k)$ to compare their
cumulative distributions. Because $\prod_i(1-r_i+r_i z)$ has only real
nonpositive roots, Newton's inequalities imply that $f_k/\binom nk$ is
log-concave~\cite{Yu2010} (extending to endpoints $0$ and $1$ by continuity),
and dividing by the geometric sequence $r^k(1-r)^{n-k}$ makes $f_k/b_k$
log-concave on an interval support. Consequently, the indices satisfying
$f_k>b_k$ form one (possibly empty) interval, and since $\sum_k(f_k-b_k)=0$, the
partial sums $D_j\coloneqq\Pr(K\le j)-\Pr(Y\le j)$ can change sign only from
negative to positive; in particular, $D_\ell<0$ forces $D_j\le0$ for all
$j<\ell$ and $D_0<0$ (since $f_0/b_0\ge1$ would make $\{k:f_k/b_k\ge1\}$ an
initial interval with nonnegative partial sums).

On the other hand, expanding the acceptance in cumulative probabilities
gives
\begin{equation}
 A-a=h\sum_{j=0}^{\ell-1}d^{-j}D_j\ge0 .
 \label{eq:pass-cdf}
\end{equation}
This excludes $D_\ell<0$. Hence $\Pr(K>\ell)\le\Pr(Y>\ell)$.
Equation~\eqref{eq:pooled-rank} then bounds the numerator in
Eq.~\eqref{eq:pass-supremum}, and $A\ge a$ bounds the denominator.
The equal rates give $K$ and $Y$ the same distribution and saturate
both bounds.
\end{proof}

At the same $A=a$ the output error can be zero. Set
$p_i=1-a^{1/\ell}$ on $\ell$ sites and the remaining rates to zero.
Then $K\le\ell$ and $A=\prod_i(1-p_i)=a$.
Near unit acceptance, $1-a=nhr+O(r^2)$ for the equal rates.
The leading term of the binomial tail in Eq.~\eqref{eq:pass-qudit}
therefore gives
\begin{equation}
 \mathcal E(a)=
 \frac{\binom n{\ell+1}}{n^{\ell+1}(d-1)^\ell}
 (1-a)^{\ell+1}+O\bigl((1-a)^{\ell+2}\bigr),
 \label{eq:pass-qudit-leading}
\end{equation}
which matches the homogeneous small-rejection asymptotics of the code.

\subsection{Qubit protocols at any acceptance probability}
\label{sec:pass-qubit}

For the punctured first-order Reed--Muller protocols of
App.~\ref{app:qrm-family}, take $n=2^m-1$, $m\ge4$, and independent
phase flips with $0\le p_i\le1/2$. Write $S$ for the binary syndrome
and $W$ for the number of flips. A logical error occurs exactly when
$S=0$ and $W$ is odd. The proof uses the full row rank of the checks, their distinct
nonzero columns $v_i$, and the existence of a logical triple.

\begin{proposition}[Sharp qubit bound]
\label{prop:pass-qubit}
For every acceptance floor $0\le a\le1$,
\begin{equation}
 \mathcal E(a)=
 \begin{cases}
  1/2,&0\le a\le1/4,\\
  t^3/a,&1/4<a\le1,
 \end{cases}
 \qquad t=\frac{1-\sqrt{(4a-1)/3}}{2}\quad(a\ge1/4).
 \label{eq:pass-qubit}
\end{equation}
The same maximum holds at every attainable exact acceptance
$A=a\in[2^{-m},1]$. At that same acceptance the minimum error is zero.
\end{proposition}

\begin{proof}
Take a logical triple with columns $u,v,u+v$. Set its three
rates to $t$ and the others to zero. Passing requires either
zero or three flips. Thus $A=(1-t)^3+t^3=a$ and $N=t^3$.
The function $F(a)=t^3$ decreases on $[1/4,1]$, so proving
$N\le F(A)$ on this interval suffices because
$N/A\le F(a)/a$ whenever $A\ge a\ge1/4$.

\emph{At most four noisy sites.} Two distinct logical triples share at most
one site. With at most four positive rates, there is at most one triple.
In its absence $N=0$. Otherwise a fourth column lies outside the span
of the triple, so a flip there always causes rejection. Dropping that
noise increases both $A$ and $N$. On the triple, put
$w=(p_1p_2p_3)^{1/3}$. Concavity of $\log(1-e^x)$ for $x<0$ gives
\begin{equation}
 A=\prod_{i=1}^3(1-p_i)+w^3\le (1-w)^3+w^3 .
 \label{eq:small-support}
\end{equation}
The right side decreases for $0\le w\le1/2$, so $w^3\le F(A)$.

\emph{Five or more noisy sites.} Suppose the continuous difference
$N-F(A)$ has a positive maximum on the compact set
$0\le p_i\le1/2$, $A\ge1/4$. At $A=1$ every rate vanishes since
$A\le1-p_i$ by conditioning on all other flips. At $A=1/4$,
$N\le A/2=F(A)$ because $K\ge0$ in Eq.~\eqref{eq:qrm-transforms}.
Thus $1/4<A<1$ at the maximum. Let $s\ge5$ count the positive
rates and put
\begin{equation}
 R=1-A,\qquad E=\Pr(S\ne0,\ W\ {\rm even}),\qquad
 \mu=-F'(A)=\frac{t^2}{1-2t},
 \quad A=1-3t+3t^2 .
 \label{eq:pass-slope}
\end{equation}
Write $q_i=\Pr(S=v_i)$ and $e_i=\Pr(S=v_i,\ W\ {\rm even})$.
Toggling the flip at site $i$ shifts the syndrome by $v_i$ and
reverses parity. It also replaces $p_i$ by $1-p_i$. Separate
affinity of the probabilities therefore gives
\begin{equation}
 (1-2p_i)\partial_i A=q_i-A,\qquad
 (1-2p_i)\partial_i N=e_i-N ,
 \qquad \partial_i=\partial/\partial p_i .
 \label{eq:pass-derivatives}
\end{equation}
At an interior positive rate, stationarity of $N-F(A)$ gives
$e_i+\mu q_i=N+\mu A$. At $p_i=1/2$ the same equality follows
directly from the toggle identities. Summing over the $s$ distinct
nonzero columns yields
\begin{equation}
 E-N\ge(s-1)N+\mu(sA-R)>4t^3+\mu(5A-R).
 \label{eq:pass-even}
\end{equation}

There is also an upper bound on the same difference. Put
$P=\prod_i(1-2p_i)$. Even parity has probability $(1+P)/2$.
In the character average for $A$ in Eq.~\eqref{eq:qrm-transforms},
each factor $1-2p_i$ occurs in exactly half the terms. The arithmetic
mean is at least the geometric mean. Including zero factors
by continuity, this gives
\begin{equation}
 A=2^{-m}\sum_{y\in\F_2^m}
    \prod_{i:y\cdot v_i=1}(1-2p_i)\ \ge\
    \prod_i(1-2p_i)^{1/2}=\sqrt P .
 \label{eq:pass-geometric}
\end{equation}
Hence
\begin{equation}
 E-N=\frac{1+P}{2}-A\le\frac{R^2}{2}.
 \label{eq:pass-two}
\end{equation}
The two estimates contradict each other. Substituting
Eq.~\eqref{eq:pass-slope} gives
\begin{equation}
 4t^3+\mu(5A-R)-\frac{R^2}{2}
 =\frac{t^2[1+t(1-2t)(8-9t)]}{2(1-2t)}>0
 \qquad (0<t<1/2).
 \label{eq:pass-contradiction}
\end{equation}
This proves the claim above the quarter threshold.

\emph{Lower acceptance and exact rates.} Since $K\ge0$, the output
error never exceeds $1/2$. A triple with rates $1/2$ attains this
value at $A=1/4$. Keeping these three rates fixed makes $K=0$
even if other sites become noisy. Indeed, no binary linear
functional is one on all three columns, so every term in the
complementary character sum contains a zero factor. Raising the
remaining rates continuously from zero to $1/2$ takes $A$ from
$1/4$ to its minimum $2^{-m}$. The zero character gives this
minimum as a lower bound. Finally, for any $a\in[2^{-m},1]$, set
rate $1-a^{1/m}$ on $m$ linearly independent columns and zero
elsewhere. Only the no-flip pattern passes, giving $A=a$ and $N=0$.
\end{proof}

\subsection{Comparing equal and unequal input errors}
\label{sec:pass-comparison}

The distinction between the two code families persists even when
almost every block passes. Let $p_{\rm out}^{\rm eq}(a)$ denote the
error obtained by fitting one common input rate to $A=a$. For the
polynomial codes this fit equals the sharp upper bound at every allowed
$a$. For the qubit codes, Eqs.~\eqref{eq:qrm-homogeneous},
\eqref{eq:qrm-cubic}, and \eqref{eq:pass-qubit} yield, at fixed $n$,
\begin{equation}
 \begin{aligned}
 p_{\rm out}^{\rm eq}(a)&=\frac{n-1}{6n^2}(1-a)^3+O((1-a)^4),\\
 \mathcal E(a)&=\frac{(1-a)^3}{27}+O((1-a)^4),\qquad
 \lim_{a\uparrow1}\frac{\mathcal E(a)}{p_{\rm out}^{\rm eq}(a)}
       =\frac{2n^2}{9(n-1)} .
 \end{aligned}
 \label{eq:pass-gap}
\end{equation}
Thus the equal-rate estimate captures the cubic dependence on rejection,
but the factor by which it underestimates the worst-case error grows linearly
with block size. Table~\ref{tab:pass-comparison} compares the two
families at $A=0.99$, where fitting equal rates to the $15$-input qubit
protocol underestimates the maximum error by a factor of $3.59$.

\begin{table}[htbp]
\centering
\renewcommand{\arraystretch}{1.12}
\begin{tabular*}{0.76\linewidth}{@{\extracolsep{\fill}}lrrr@{}}
\toprule
Protocol & Inputs $n$ & Equal-rate $p_{\rm out}$ & Maximum $p_{\rm out}$\\
\midrule
Qubit & 15  & $1.054\times10^{-8}$  & $3.779\times10^{-8}$\\
Qubit & 31  & $5.284\times10^{-9}$  & $3.779\times10^{-8}$\\
Qubit & 63  & $2.644\times10^{-9}$  & $3.779\times10^{-8}$\\
Qubit & 127 & $1.322\times10^{-9}$  & $3.779\times10^{-8}$\\
\midrule
$d=5$, $\ell=1$  & 4  & $9.519\times10^{-6}$  & $9.519\times10^{-6}$\\
$d=7$, $\ell=1$  & 6  & $7.047\times10^{-6}$  & $7.047\times10^{-6}$\\
$d=11$, $\ell=3$ & 10 & $2.148\times10^{-13}$ & $2.148\times10^{-13}$\\
$d=13$, $\ell=3$ & 12 & $1.413\times10^{-13}$ & $1.413\times10^{-13}$\\
\bottomrule
\end{tabular*}
\caption{Conditional output errors evaluated at $A=0.99$.
The third column assumes equal input error rates, whereas the fourth allows
arbitrary unequal rates under independent symmetric phase noise. Qubit entries
invert Eq.~\eqref{eq:qrm-acceptance} for the equal-rate column and evaluate
Eq.~\eqref{eq:pass-qubit} for the maximum; polynomial-code entries solve the
binomial acceptance equation of Proposition~\ref{prop:pass-qudit} by bisection.
Values are rounded to four significant figures.}
\label{tab:pass-comparison}
\end{table}

\subsection{A confidence bound from a finite number of attempts}
\label{sec:pass-confidence}

In an experiment the pass fraction fluctuates. Suppose $M$ is fixed
in advance, all attempts are recorded, and the blocks are independent
with the same vector of input error rates. The number $X$ of passes
then has a binomial distribution with parameters $M$ and $A$.
For $0<\alpha<1$, use the one-sided Clopper--Pearson lower confidence
limit $a_L(X)$~\cite{ClopperPearson1934}. Set $a_L(0)=0$. For
$x\ge1$, choose $a_L(x)$ to solve
\begin{equation}
 \sum_{j=x}^M\binom Mj a_L(x)^j[1-a_L(x)]^{M-j}=\alpha .
 \label{eq:pass-confidence}
\end{equation}
Inverting this binomial tail gives
$\Pr_A\{a_L(X)\le A\}\ge1-\alpha$.
On this event the actual rates are feasible in
Eq.~\eqref{eq:pass-supremum}. For polynomial codes, evaluate
Eq.~\eqref{eq:pass-qudit} at $\max\{a_L(X),d^{-\ell}\}$.
For qubits evaluate Eq.~\eqref{eq:pass-qubit} at $a_L(X)$.
This gives $1/2$ when $a_L(X)\le1/4$.
The resulting upper confidence
limit on $p_{\rm out}$ has coverage at least $1-\alpha$.

For example, if all $100$ planned attempts pass, the
one-sided $95\%$ lower limit is $0.05^{1/100}\simeq0.970487$.
The corresponding upper limits on the conditional error, rounded
upward, are $1.011\times10^{-6}$ for the qubit family and
$1.706\times10^{-11}$ for the polynomial code with $d=11$ and
$\ell=3$. These values illustrate the inference under the specified
model. The pass record alone cannot establish that model.
For instance, a correlated source could apply either no error or a
fixed logical triple. Every block would pass, while the probability
of choosing the triple could be any number in $[0,1]$. Faults in the
checks or other stabilizer operations would also require a separate
treatment.

\end{document}